\documentclass[twocolumn,floatfix,superscriptaddress,prl,aps,10pt,longbibliography]{revtex4-2}
\usepackage{times}
\usepackage{amssymb}
\usepackage{color}
\usepackage{amsmath}
\usepackage{mathtools}
\usepackage{amsbsy}
\usepackage{amsthm}
\usepackage{graphicx}
\usepackage{bbm}
\usepackage{bm}
\usepackage{epsfig}
\usepackage{xfrac}
\usepackage{xcolor}
\usepackage{enumerate}
\usepackage{multirow}
\usepackage{soul}
\usepackage[normalem]{ulem}
\definecolor{myurlcolor}{rgb}{0,0,0.7}
\definecolor{myrefcolor}{rgb}{0.8,0,0}
\usepackage[unicode=true,pdfusetitle, bookmarks=true,bookmarksnumbered=false,bookmarksopen=false, breaklinks=false,pdfborder={0 0 0},backref=false,colorlinks=true, linkcolor=myrefcolor,citecolor=myurlcolor,urlcolor=myurlcolor]{hyperref}

\newcommand{\tr}[0]{\mathrm{Tr}}

\usepackage{braket}
\newcommand{\thmref}[1]{\hyperref[#1]{Theorem~\ref{#1}}}
\newcommand{\lemmaref}[1]{\hyperref[#1]{Lemma~\ref{#1}}}
\newcommand{\figref}[1]{\hyperref[#1]{Fig.~\ref{#1}}}
\newcommand{\figaref}[1]{\hyperref[#1]{Fig.~\ref{#1}a}}
\newcommand{\figbref}[1]{\hyperref[#1]{Fig.~\ref{#1}b}}
\newcommand{\figcref}[1]{\hyperref[#1]{Fig.~\ref{#1}c}}
\renewcommand{\eqref}[1]{\hyperref[#1]{Eq.~(\ref{#1})}}
\newcommand{\eqsref}[2]{\hyperref[#1]{Eqs.~(\ref{#1})-(\ref{#2})}}
\newcommand{\appref}[1]{\hyperref[#1]{Appx.~\ref{#1}}}

\usepackage{dsfont}

\usepackage{tabularray}
\usepackage{orcidlink}
\usepackage{tikz}
\usetikzlibrary{arrows.meta,decorations.pathmorphing}

\newcommand{\ec}{\epsilon_{\rm c}}

\newcommand{\cin}{c_{\rm in}}
\newcommand{\cout}{c_{\rm out}}
\newcommand{\cdet}{c_{\rm det}}

\newcommand{\dw}{\partial_\omega}
\newcommand{\nth}{n_{\rm th}}
\definecolor{critblue}{HTML}{2A78D6}
\definecolor{drvorange}{HTML}{EB6834}
\everymath{\thickmuskip=2.5mu plus 1mu\medmuskip=2mu plus 1mu}
\begin{document}

\title{Criticality enables optimal quantum sensing with noisy detectors}

\author{Wojciech G{\'o}recki\,
\orcidlink{0000-0001-9912-9186}}
\affiliation{Freie Universit{\"a}t Berlin, Fachbereich Physik and Dahlem
Center for Complex Quantum Systems, Arnimallee 14, 14195 Berlin, Germany}
\author{Francesco Albarelli\,
\orcidlink{0000-0001-5775-168X}}
\affiliation{Università di Parma, Dipartimento di Scienze Matematiche, Fisiche e Informatiche, I-43124 Parma, Italy}
\affiliation{INFN—Sezione di Milano-Bicocca, Gruppo Collegato di Parma, I-43124 Parma, Italy}
\author{Simone Felicetti\,
\orcidlink{0000-0003-0447-5380}}
\affiliation{Institute for Complex Systems, National Research Council (ISC-CNR), Via dei Taurini 19, 00185 Rome, Italy}
\affiliation{Physics Department, Sapienza University, P.le A. Moro 2, 00185 Rome, Italy}
\author{Roberto Di Candia\,
\orcidlink{0000-0001-9087-2125}}
\affiliation{Department of Information and Communications Engineering, Aalto University, Espoo, 02150 Finland}
\affiliation{Dip. Fisica, University of Pavia, via Bassi 6, I-27100 Pavia, Italy}

\begin{abstract}
Critical quantum metrology exploits the enhanced susceptibility of quantum systems near a phase transition to improve parameter estimation, yet its practical advantage over noncritical strategies remains an open question. Indeed, in the presence of intrinsic loss, noncritical, or even classical, strategies can attain the fundamental precision bound at long times, as exemplified by frequency estimation with a linear resonator driven by coherent light. Here, we show that detection imperfections change this picture. We prove that, with finite detection efficiency, this bound cannot be reached by a linear resonator for any input, even if squeezed or entangled with an ancilla. In contrast, a continuously-monitored parametric resonator operated at criticality can approach it despite substantial detector noise. We identify critical slowing down as the origin of this robustness, as it induces long-time correlations that encode the parameter in a narrow peak in the quadrature spectrum, far above the detector noise. Remarkably, the parameter can be inferred from the peak linewidth, which is independent of the detector, eliminating the need to calibrate the detection chain. Our results establish a practical advantage of critical quantum sensors in regimes dominated by detector inefficiency and noise.
\end{abstract}

\maketitle

{\it Introduction---}
The strong sensitivity of systems near a phase transition to small parameter changes has long been exploited in sensing, from bubble chambers and transition-edge sensors, which turn small perturbations into macroscopic signals~\cite{glaser1952some,irwin1995application}, to the more recent development of critical quantum metrology~\cite{zanardi2008quantum,rams2018limits,montenegro2025review,mihailescu2026critical}. In quantum systems, this sensitivity can translate into enhanced estimation precision, both through the properties of ground or steady states near a phase transition~\cite{zanardi2008quantum,fernandez2017quantum,rams2018limits,garbe2020critical,di2023critical} and through dynamical protocols that harness the critical response during the system's evolution~\cite{chu2021dynamic,garbe2022critical,garbe2022exponential,alushi2024optimality}. In both cases, the system's own quantum fluctuations provide a route to enhanced parameter estimation, without requiring specially engineered quantum probes to be prepared in advance~\cite{frerot2018quantum,mihailescu2026critical}. These ideas have been developed in many-body spin systems~\cite{zanardi2008quantum,rams2018limits,frerot2018quantum,montenegro2021global,he2023stark}, finite-component systems~\cite{garbe2020critical,chu2021dynamic,garbe2022critical,di2023critical}, driven-dissipative systems~\cite{fernandez2017quantum,heugel2019quantum}, and continuously monitored systems~\cite{ilias2022criticality,ilias2024criticality,zhang2025enhancing,zhang2026criticality,Albarelli2026a}. Critical quantum sensing has also been demonstrated experimentally with nuclear spins~\cite{liu2021experimental}, Rydberg gases~\cite{ding2022enhanced}, and superconducting circuits~\cite{beaulieu2025criticality,yu2025experimental}.

Whether the enhanced sensitivity of critical systems translates into a genuine metrological advantage over noncritical strategies has been debated, and the answer depends on how resources are accounted for~\cite{rams2018limits,alushi2024optimality,gorecki2025interplay}. In particular, critical slowing down increases the time required to approach a critical state~\cite{rams2018limits,gietka2021adiabatic,garbe2022critical,chu2023strong,gorecki2025interplay,gyhm2026fundamental}. Once this time is taken into account, critical and noncritical protocols are subject to the same fundamental bounds, which are already attainable by noncritical strategies~\cite{demkowicz2017adaptive,rams2018limits,gorecki2025interplay}. This holds both for continuous monitoring of steady states and for prepare--measure--repeat protocols~\cite{alushi2024optimality,gorecki2025interplay,gorecki2026time,OConnor2026d}. In the presence of noise such as photon loss, Heisenberg scaling is ruled out at long sensing times, and any strategy can improve on the standard quantum limit by at most a constant factor~\cite{escher2011general,demkowicz2012elusive,demkowicz2017adaptive,zhou2018achieving,gorecki2025interplay}. Since such noise is unavoidable in practice, the relevant question is which protocols attain the optimal constant~\cite{gorecki2025interplay}. For cavity-frequency estimation, assuming ideal detection, the optimal constant is attained both by a parametric resonator operated close to threshold~\cite{blinova2026critical} and by a linear resonator driven by coherent light~\cite{gorecki2025interplay}. Any advantage of criticality should then be sought in the practical conditions under which these bounds are reached, such as imperfect control~\cite{mihailescu2025uncertain} or imperfect detection. In fact, inefficiency and noise of the detector~\cite{clerk2010introduction} can reduce the attainable precision, particularly for strategies relying on quantum probe states, as exemplified by squeezed-light sensing, where these imperfections reduce the detected squeezing responsible for the metrological advantage~\cite{lsc2011gravitational,aasi2013enhanced,demkowicz2013fundamental,demkowicz2015quantum,tse2019quantum,frascella2021overcoming,len2022quantum,zhou2023optimal}.

\begin{figure}[t]
  \centering
  \includegraphics[width=\columnwidth]{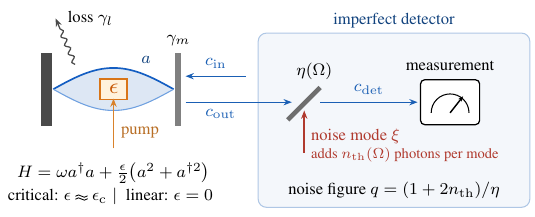}
\caption{\textbf{Frequency estimation setup.} Cavity mode $a$ loses photons to unobserved modes at rate
$\gamma_l$ and to the readout port at rate $\gamma_m$.
The critical protocol uses a vacuum input $\cin$ and
parametric pumping near its critical amplitude
$\epsilon_{\rm c}$, with $H$ written in the frame
rotating at half the pump frequency.
The linear protocol, $\epsilon=0$, allows any input,
possibly entangled with an ancilla. A beam splitter
of transmissivity $\eta(\Omega)$ mixes $\cout$ with
a thermal mode $\xi$, yielding the measured field $\cdet$.
For vacuum $\cout$, $\cdet$ has thermal occupation
$\nth(\Omega)$ per frequency mode.
The detector noise figure referred to the cavity output
is $q(\Omega)=[1+2\nth(\Omega)]/\eta(\Omega)\geq1$.
For the critical protocol, only $q(0)$ matters to leading order.}
  \label{fig:scheme}
\end{figure}

In this Letter, we show that, with imperfect detection, criticality can provide a genuine metrological advantage. We first show that, at a fixed mean intracavity photon number, no input state to a linear resonator can overcome the limits imposed by detector inefficiency on cavity-frequency estimation, regardless of the degree of squeezing or entanglement with an ancilla. In contrast, we show that a parametric resonator, which undergoes a driven-dissipative phase transition, can approach the fundamental precision bound even in the presence of substantial detector-added noise. Such robustness is unusual for quantum strategies. We identify critical slowing down as its  physical origin. It increases the correlation time of the output field, concentrating the parameter information in a narrow spectral peak that stands far above the detector noise. Remarkably, because the linewidth of this peak depends on the parameter but not on the added noise, no calibration of the detection chain is needed. This robustness holds also for colored noise that is independent of the parameter, such as a thermal background or the electronic noise of the readout. Our results can be applied to fully connected spin models, which can be mapped onto this resonator~\cite{Dusuel05,Hwang15,Peng19,Kirton_review,garbe2022critical}. More broadly, since the mechanism relies on generic features of dissipative criticality, it can be readily extended to a wider class of critical sensing platforms~\cite{montenegro2025review,mihailescu2026critical, alushi2025collective}.


{\it The model---}
We consider a single bosonic mode $a$ with the Hamiltonian
\begin{equation}
\label{eq:H}
H=\omega a^\dagger a+\frac{\epsilon}{2}\big(a^2+a^{\dagger2}\big),
\end{equation}
where, in a frame rotating at half the pump frequency, $\omega \geq0$ is the detuning of the cavity and $\epsilon$ is the real amplitude of the parametric pump~\cite{di2023critical}. This Hamiltonian describes parametrically pumped resonators, realized in circuit QED with Josephson and kinetic-inductance devices~\cite{zhong2013squeezing,frasca2024three,beaulieu2025observation,beaulieu2025criticality}, and optical parametric oscillators below threshold~\cite{vahlbruch2016detection,schnabel2017squeezed}. It also describes fully connected models, such as the quantum Rabi~\cite{Hwang15}, Lipkin–Meshkov–Glick~\cite{Dusuel05} and Dicke models~\cite{Kirton_review,Peng19}, in their thermodynamic limit~\cite{garbe2022critical}, which have been realized with a trapped ion~\cite{cai2021observation} and with a Bose--Einstein condensate in an optical cavity~\cite{baumann2010dicke}. We work in the Gaussian approximation, i.e., in the regime where the nonlinearity needed to realize \eqref{eq:H} is negligible~\cite{Bartolo16,di2023critical}.  

The cavity loses photons through two channels (see \figref{fig:scheme}). The rate $\gamma_{l}$ accounts for intrinsic losses, such as absorption, scattering, or leakage into modes that cannot be collected. These photons are never observed, and $\gamma_{l}$ is fixed by the device. We assume the environment to be at zero temperature, although our results can be readily adapted to thermal environments. The rate $\gamma_{m}$ belongs to a controllable readout port. Its input and output fields $\cin$ and $\cout$ are normalized as $[c(t),c^\dagger(t')]=\delta(t-t')$, and are related by $\cout=\sqrt{\gamma_{m}}\,a-\cin$~\cite{gardiner1985input,walls2007quantum}. Here, $a$ is governed by the Langevin equation
\begin{align}
\dot a&=i[H,a]-\frac{\gamma}{2}a+\sqrt{\gamma_m}\,\cin+\sqrt{\gamma_l}\,b_{\rm in},
\end{align}
where $b_{\rm in}$ is assumed to be in a vacuum state, and the mode $a$ is damped at the total rate $\gamma=\gamma_{l}+\gamma_{m}$. The parameter to be estimated is the detuning $\omega$, whose precise determination is relevant to several applications, including magnetic flux sensing in superconducting loops~\cite{hatridge2011dispersive,levenson2013dispersive,luomahaara2014kinetic} and the readout of dispersively coupled qubits~\cite{blais2021circuit}, longitudinally coupled qubits~\cite{beaulieu2026fast} or resonators~\cite{Potts2025}, and electromechanical modes~\cite{aspelmeyer2014cavity}.



We model an imperfect detector as a phase-insensitive Gaussian channel,
\begin{equation}
\label{eq:bs}
\cdet[\Omega]=\sqrt{\eta(\Omega)}\,\cout[\Omega]+\sqrt{1-\eta(\Omega)}\,\xi[\Omega],
\end{equation}
followed by a measurement of $\cdet$ (see \figref{fig:scheme}), where $c[\Omega]=(2\pi)^{-1/2}\int e^{i\Omega t}c(t)\,dt$. Here $\eta$ is the detection efficiency, which may depend on frequency, and $\xi$ is a bosonic noise field, independent of $\cout$ and $\omega$, in a stationary Gaussian thermal state with $\langle\xi[\Omega]\xi^\dagger[\Omega']\rangle=[1+\nth(\Omega)/(1-\eta(\Omega))]\,\delta(\Omega-\Omega')$. The detector thus adds Gaussian noise, such that a vacuum input is detected as thermal light with occupation $\nth(\Omega)$. This model describes the imperfections of the readout chain that act on the field before it is measured, such as losses, thermal photons added by its components, and the noise of phase-insensitive amplifiers~\cite{clerk2010introduction}. It also includes additive noise of the readout, such as the electronic noise in homodyne or heterodyne detection, provided it is stationary, Gaussian, and independent of the signal.

We consider as metrological resources the duration $T$ of the protocol and the mean photon number in the cavity, $\bar N=T^{-1}\int_0^T\langle a^\dagger(t)a(t)\rangle\,dt$. This choice is relevant whenever the intracavity field must be limited to keep the measurement noninvasive. Strong fields can, for example, heat microcavities and shift their resonance frequency~\cite{carmon2004dynamical}, damage biological samples~\cite{taylor2013biological}, or drive dispersively coupled systems into unwanted transitions~\cite{sank2016measurement,beaulieu2026fast}.

The unknown parameter $\omega$ enters the dynamics through the generator $a^\dagger a$, while the unobserved loss is described by the Lindblad operator $L=\sqrt{\gamma_{l}}\,a$.
Since $a^\dagger a\propto L^\dagger L$, the generator lies in the span of $\{\openone,L,L^\dagger,L^\dagger L\}$, so that Heisenberg scaling is unattainable~\cite{demkowicz2017adaptive,zhou2018achieving,wan2022bounds}. At fixed $\bar N$, the quantum Fisher information (QFI) $F_Q$ of any strategy, including adaptive and ancilla-assisted ones, is indeed bounded by~\footnote{See the Supplemental Material of Ref.~\cite{gorecki2026time}, where $\gamma_0$ and $\gamma_1$ correspond to our $\gamma_l$ and $\gamma_m$ respectively.}
\begin{equation}
\label{eq:bound}
\frac{F_Q}{T}\le\frac{4\bar N}{\gamma_{l}}.
\end{equation}
The bound holds for any duration $T$ and depends only on $\gamma_{l}$ and $\bar N$. In the following, we compare protocols that last much longer than the time needed to reach their stationary regime, so that transients are negligible, through the QFI rate $F_Q/T$ at fixed $\bar N$. This is the relevant regime for high-precision sensing. 

{\it Linear resonator---}
We first consider as a benchmark the linear-resonator protocol, described by \eqref{eq:H} with $\epsilon=0$. The cavity is probed through the port by light in an arbitrary state, possibly entangled with an ancilla, and the detected field is subject to a general measurement, including a collective one over the whole duration of the protocol, so that the relevant figure of merit is the QFI of the detected field $\cdet$~\cite{braunstein1994statistical}. For an ideal detector, this protocol attains the bound \eqref{eq:bound} already with a coherent input~\cite{gorecki2025interplay,fnhomodyne}.

A linear cavity acts on each frequency separately:
\begin{align}
\cdet[\Omega]&=h_\Omega\,\cin[\Omega]+f_\Omega\,b_{\rm in}[\Omega]+\sqrt{1-\eta(\Omega)}\,\xi[\Omega],\label{eq:hOmega}\\
h_\Omega&=\sqrt{\eta(\Omega)}\bigg(\frac{\gamma_{m}}{\gamma/2+i(\omega-\Omega)}-1\bigg),\nonumber\\
f_\Omega&=\frac{\sqrt{\eta(\Omega)\gamma_{m}\gamma_{l}}}{\gamma/2+i(\omega-\Omega)},\nonumber
\end{align}
where $b_{\rm in}$ is the vacuum field that enters through the unobserved channel. The intracavity photon number depends only on the photon spectrum of the input, $\nu(\Omega)=\langle\cin^\dagger[\Omega]\cin[\Omega]\rangle$, i.e.,
\begin{equation}
\label{eq:resource}
\bar NT \approx \int w_\Omega\,\nu(\Omega)\,d\Omega,\quad w_\Omega=\frac{\gamma_{m}}{(\gamma/2)^2+(\omega-\Omega)^2}.
\end{equation}

For a coherent drive, each frequency mode of $\cdet$ is in a displaced thermal state whose mean depends on $\omega$, and the QFI is ${F_Q^{\rm coh}=4\int|\dw h_\Omega|^2\nu_{\rm coh}(\Omega)/[1+2\nth(\Omega)]\,d\Omega}$~\cite{SM}. Since ${|\dw h_\Omega|^2=\eta(\Omega)\,w_\Omega^2}$, \eqref{eq:resource} gives
\begin{equation}
\label{eq:coh}
\frac{F_Q^{\rm coh}}{T}=\int\gamma_l w_\Omega\,\frac{p_{\rm coh}(\Omega)}{q(\Omega)}\,d\Omega\cdot\frac{4\bar N}{\gamma_l},
\end{equation}
where ${p(\Omega)=w_\Omega\nu(\Omega)/(\bar NT)}$ is the normalized spectrum of the intracavity photons, ${q(\Omega)=[1+2\nth(\Omega)]/\eta(\Omega)}$ is the noise figure of the detector referred to the output of the cavity~\footnote{Equivalently, $q(\Omega)=1+2A(\Omega)$, where $A=\nth/\eta+(1-\eta)/(2\eta)$ is the noise added by the detection chain, in units of quanta~\cite{caves1982quantum,clerk2010introduction,krantz2019quantum}.}. The factor ${\gamma_l w_\Omega}$ is at most one, and it equals one for a drive on resonance, ${\Omega=\omega}$, with an impedance-matched port, ${\gamma_m=\gamma_l}$, where the reflected drive and the light leaking out of the cavity cancel. Such a drive yields ${F_Q^{\rm coh}/T=q(\omega)^{-1}\cdot4\bar N/\gamma_l}$, which can be attained by homodyne detection~\cite{SM}. If the detector is less noisy away from the resonance, it can be advantageous to drive at the frequency that minimizes ${q(\Omega)/(\gamma_l w_\Omega)}$, with the port coupling adjusted accordingly~\cite{SM}. Since $\gamma_l w_\Omega\le1$, the QFI rate of a
coherent drive is bounded by
$q_{\min}^{-1}\cdot4\bar N/\gamma_l$,
where $q_{\min}=\min_\Omega q(\Omega)$. 

For a general input, which may be squeezed, correlated across frequencies, or entangled with an ancilla, the frequency modes of the detected field are correlated, and the QFI has no closed form. Assuming input states where \eqref{eq:resource} is a valid approximation for $\bar N T$~\cite{SM}, we bound the QFI with a purification argument, similarly to the bounds for lossy interferometry and for an intrinsically lossy mode~\cite{gorecki2025interplay,demkowicz2017adaptive,escher2011general,demkowicz2012elusive}. We write the noisy detector as a pure loss of transmissivity ${\eta(\Omega)/[1+\nth(\Omega)]}$ followed by a quantum-limited amplifier of gain ${1+\nth(\Omega)}$ at each frequency, and we purify both the lost light and the idler mode of the amplifier. In the purification, we are free to distribute the $\omega$-dependence of the global state between two degrees of freedom: the environment of the loss and the idler of the amplifier. The first corresponds to transferring signal photons into the environment of the loss, the second to creating correlated pairs of photons in the signal and in the idler. We choose, at each frequency, the split that minimizes the QFI of the global state. Since different frequencies excite orthogonal states of the environment, correlations of the input do not help, and maximizing over the input spectrum at fixed $\bar N$ gives~\cite{SM}
\begin{equation}
\label{eq:etabound}
\begin{aligned}
\frac{F_Q}{T}&\le\frac{2(1+\bar N)}{1+(1+2\bar N)\,q^\star}\cdot\frac{4\bar N}{\gamma_l},\quad {\rm where}\\
q^\star&=\min_\Omega\bigg[1+\frac{1+\sqrt{1+4(\Omega-\omega)^2/\gamma_l^2}}{2}\,\big(q(\Omega)-1\big)\bigg].
\end{aligned}
\end{equation}
Here $q^\star$ is an effective noise figure. In general, $q^\star$ is not the value of $q(\Omega)$ at any particular frequency, but it lies between the lowest noise figure of the detector and its value at the cavity resonance, ${q_{\min}\le q^\star\le q(\omega)}$.
A displaced squeezed input reaches a a QFI rate ${(q^\star)^{-1}\cdot4\bar N/\gamma_l}$ at every $\bar N$~\cite{SM} 
so that \eqref{eq:etabound} is tight up to a relative correction smaller than ${1/(1+2\bar N)}$.
For a detector independent of frequency, ${q^\star=q_{\min}=q(\omega)}$, and the same
rate is already attained by a resonant coherent drive. 
so that for large $\bar N$ nonclassical light offers no advantage. In any case, no input, however nonclassical, can reach the bound~\eqref{eq:bound} with an imperfect detector.

Note that the bound assumes that no active element processes the output before the detector. For instance, amplifying the output before noisy detection, e.g., with a phase-sensitive amplifier, can circumvent detection losses~\cite{leonhardt1994high,frascella2021overcoming,dallarno2010purification}, in the spirit of general protocols that process the signal before an imperfect measurement~\cite{len2022quantum,zhou2023optimal}.  
Even so, in practice the efficiency remains limited by lossy elements between the sensor and the amplifier~\cite{malnou2019squeezed,aumentado2020superconducting}. Our model accounts for all these imperfections effectively, through $\eta$ and $\nth$. As we now show, the critical resonator overcomes this limitation.

\begin{figure*}[t]
\centering
\includegraphics[width=\textwidth]{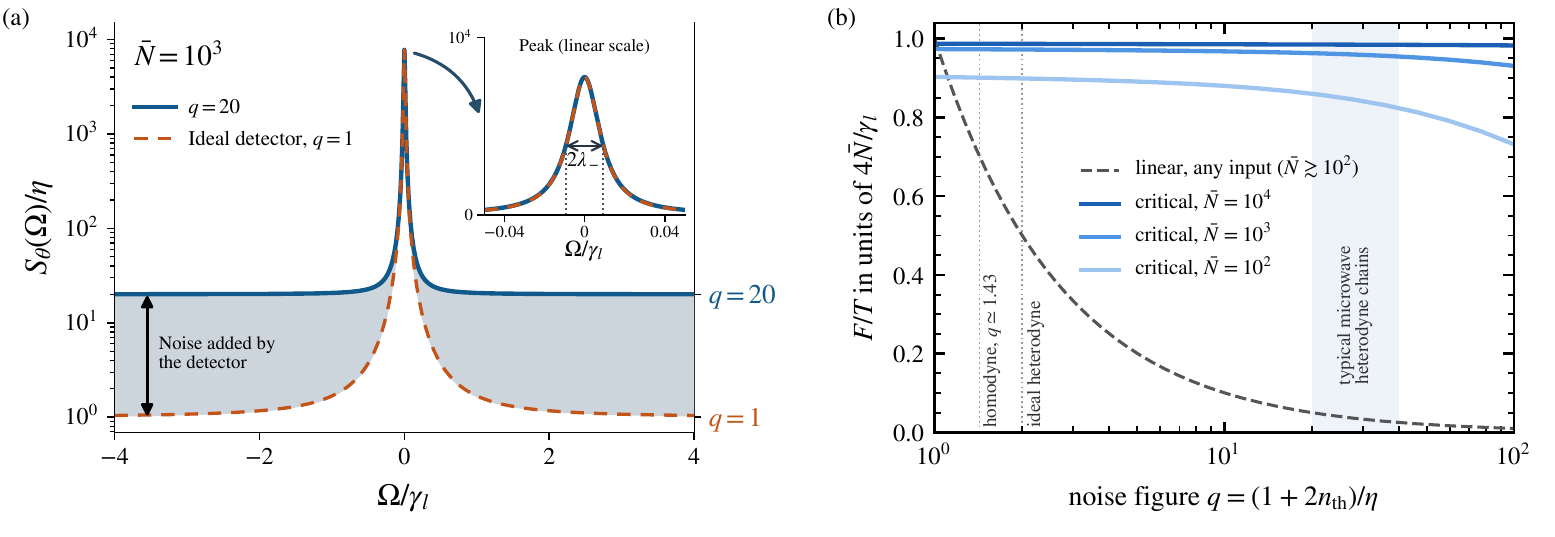}
\caption{
{We assume frequency-independent
detection efficiency and added noise.
\bf (a)} Spectrum of the measured quadrature in the
critical protocol, \eqref{eq:Slor}, normalized by $\eta$, for $\bar N=10^3$ and $q=20$
(solid line). The measured quadrature $\theta$ maximizes
the strength $g_\theta$ of the narrow line, and the working
point, $\omega\simeq4.3\gamma_{\rm l}$ and
$\gamma_{\rm m}\simeq0.009\gamma_{\rm l}$, maximizes the
Fisher information. The dashed line shows the same resonator
with an ideal detector, $q=1$, and the gray region the noise
added by the detector. The imperfect detector raises the
noise floor but leaves the linewidth unchanged. The inset
shows the narrow peak on a linear scale, highlighting that
its full width at half maximum $2\lambda_-$ is the same
for both detectors.
{\bf (b)} Exact Fisher information of the critical protocol
as a function of the noise figure $q$ (solid lines).
Here, we assume a fully calibrated detector.
The working point is fixed to
$\omega\simeq2.3\gamma_{\rm l}$ and
$\gamma_{\rm m}\simeq0.045\gamma_{\rm l}$ for $\bar N=10^2$,
$\omega\simeq4.3\gamma_{\rm l}$ and
$\gamma_{\rm m}\simeq0.009\gamma_{\rm l}$ for $\bar N=10^3$,
and $\omega\simeq9.6\gamma_{\rm l}$ and
$\gamma_{\rm m}\simeq0.009\gamma_{\rm l}$ for $\bar N=10^4$.
The vertical dotted lines mark a representative noise
figure for microwave homodyne detection
($q\simeq1.43$)~\cite{malnou2019squeezed} and the
quantum limit of heterodyne detection
($q=2$)~\cite{caves1982quantum}.
The blue band indicates the typical range of noise figures
for microwave heterodyne readout chains
($q=20$--$40$)~\cite{krantz2019quantum}. 
}
\label{fig:spectrum}
\end{figure*}

{\it Critical protocol---}
We now turn to the critical model in the Gaussian approximation, described by \eqref{eq:H}, with the input port $\cin$ in the vacuum. Both inputs then act on the cavity as a single loss channel with the total rate $\gamma=\gamma_{l}+\gamma_{m}$. Below the critical point, $\epsilon<\ec\equiv\sqrt{\omega^2+\gamma^2/4}$, the steady state is a zero-mean Gaussian state with $\bar N=\epsilon^2/(2\Delta)$, where $\Delta\equiv\ec^2-\epsilon^2$, so that the photon number increases as the pump approaches $\ec$. The price is critical slowing down, as the slowest relaxation rate, $\lambda_-=\gamma/2-\sqrt{\epsilon^2-\omega^2}\simeq\Delta/\gamma$, decreases as $\ec^2/(2\gamma\bar N)$. It sets the time needed to reach the steady state, which we assume to be much shorter than the duration of the protocol, as well as the correlation time $1/\lambda_-$ of the output field~\cite{gorecki2026time}. We assume that the pump amplitude can be tuned, so that the cavity reaches a given $\bar N$ by setting $\epsilon=\ec\sqrt{2\bar N/(1+2\bar N)}$. 

We consider the measurement of a single quadrature of the output, either by homodyne detection or from a heterodyne record, whose additional vacuum noise is included in our detector model. The measured quadrature, $I_\theta(t)=e^{-i\theta}\cdet(t)+e^{i\theta}\cdet^\dagger(t)$, where $\theta$ is the phase of the local oscillator, is a stationary Gaussian process with the spectrum
\begin{equation}
\label{eq:Sdef}
S_\theta(\Omega)=\int d\tau\,e^{i\Omega\tau}\,\langle I_\theta(t+\tau)\,I_\theta(t)\rangle,
\end{equation}
normalized such that the vacuum gives $S_\theta=1$, and $t\gg\lambda_-^{-1}$. We assume frequency-independent detection efficiency and added noise ($\eta(\Omega)=\eta$ and
$\nth(\Omega)=\nth$), the measured spectrum consists of two Lorentzian
contributions of half-widths $\lambda_\pm$ on a noise
floor set by the detector~\cite{SM},
\begin{equation}\label{eq:Slor}
S_\theta(\Omega)=\eta\bigg[
q+\frac{g_\theta}{\Omega^2+\lambda_-^2}
-\frac{g_{-\theta}}{\Omega^2+\lambda_+^2}
\bigg],
\end{equation}
where $\lambda_+=\gamma/2+\sqrt{\epsilon^2-\omega^2}$ and $g_\theta=\gamma_{m}\epsilon\big(\epsilon-\omega\cos2\theta-\sqrt{\epsilon^2-\omega^2}\,\sin2\theta\big)/\sqrt{\epsilon^2-\omega^2}$. 

For a long stationary Gaussian record, the Fourier components
are asymptotically independent, and the Fisher information
is given by the Whittle formula~\cite{whittle1953estimation},
$F/T=(4\pi)^{-1}\int(\dw S_\theta/S_\theta)^2d\Omega$. Near criticality, the broad Lorentzian varies on a
frequency scale $\lambda_+\simeq\gamma$, whereas the
narrow one has a width
$\lambda_-\simeq\ec^2/(2\gamma\bar N)$. 
To identify the dominant contribution to the Fisher
information, we neglect the broad Lorentzian and the
dependence of $g_\theta$ on $\omega$. To leading order,
we thus obtain~\cite{SM}
\begin{equation}
\label{eq:ratio}
\Big|\frac{\dw S_\theta}{S_\theta}\Big|\simeq
\frac{2\lambda_-^2}{\Omega^2+\lambda_-^2}
\Big|\frac{\dw\lambda_-}{\lambda_-}\Big|
\frac{1}{1+q(\Omega^2+\lambda_-^2)/g_\theta}.
\end{equation}
The information is thus carried by the linewidth, whose
relative sensitivity scales as
$\dw\lambda_-/\lambda_-
\simeq4\omega\bar N/\ec^2$,
and is concentrated at $|\Omega|\lesssim\lambda_-$.
The diverging correlation time $1/\lambda_-$ thus
concentrates the information in a narrow spectral peak
whose linewidth is highly sensitive to $\omega$.

This observation allows us to extend the analysis to
frequency-dependent detection imperfections. As criticality
is approached, any sufficiently smooth detector response
becomes effectively constant across the narrow line.
Since the overall factor $\eta$ in \eqref{eq:Slor} drops
out of the logarithmic derivative, the detector enters
the leading-order analysis only through its zero-frequency
noise figure, i.e., $q(0)=[1+2\nth(0)]/\eta(0)$~\cite{SM}.

The last factor in \eqref{eq:ratio} quantifies the reduction
in sensitivity due to the noise floor, which is independent
of $\omega$. At the peak, the narrow line exceeds the floor
by a factor $\kappa=g_\theta/(q\lambda_-^2)$,
which for the quadrature maximizing $g_\theta$ scales as
$\kappa\propto\gamma_m\gamma\bar N^2/(q\ec^2)$.
For $\kappa\gg1$, detector
noise is therefore negligible over the frequencies carrying
most of the information (see \figref{fig:spectrum}(a)).
Moreover, detection imperfections affect the height of the
peak and the noise floor but leave the linewidth unchanged
in this regime, eliminating the need to calibrate the
detection chain.

For the quadrature angle maximizing $g_\theta$ and
$\kappa\gg1$, a systematic expansion of the Whittle
formula using the full spectrum \eqref{eq:Slor}
gives~\cite{SM}
\begin{equation}
\label{eq:Fcompact}
\frac{F}{T}\simeq\frac{4\bar N}{\gamma}\cdot\frac{\omega^2}{\ec^2}\cdot\bigg(1+\frac{\ec^2}{2\gamma^2\bar N}\bigg)^{-1}\cdot\bigg(1-\frac{4}{\kappa}\bigg).
\end{equation}
The first factor is the bound \eqref{eq:bound} with $\gamma$ in place of $\gamma_{l}$, which favors a weakly coupled port ($\gamma_m\ll\gamma_l$), while the second factor favors a large detuning ($\omega\gg\gamma_l$). The detector enters only through the last factor, which approaches one as $\kappa$ grows. For large $\bar N$, the protocol approaches optimality for
any quadrature angle with a nonvanishing overlap with the critical mode, making it robust to the choice of $\theta$. Using $\omega\simeq\gamma_{l}(\bar N/2)^{1/4}$ and $\gamma_{m}\propto\bar N^{-3/4}\gamma_{l}$ as an approximation of optimal values, 
we obtain our second main result, which shows that for large $\bar N$ the detector imperfection are negligible in the critical protocol~\cite{SM},
\begin{equation}
\label{eq:critopt}
\frac{F}{T}\gtrsim\bigg[1-\frac{1}{\sqrt{2\bar N}}-\underbrace{\bigg(\frac{\sqrt{q}-1}{2^{1/4}\bar N^{3/4}}+\frac{1-q^{-1/4}}{2^{11/8}\bar N^{5/8}}\bigg)}_{\text{loss due to imperfect detection}}\bigg]\frac{4\bar N}{\gamma_{l}}.
\end{equation}
Note that with these values $\gamma\simeq\gamma_{l}$, consistently with the results found for an ideal detector in Ref.~\cite{blinova2026critical}. The loss decays faster than the ideal-detector correction $\propto\bar N^{-1/2}$, and thus becomes negligible for large $\bar N$. Note that \eqref{eq:critopt} holds for a specific measurement, so that the comparison with \eqref{eq:etabound}, which holds for any input to a linear resonator and any measurement, is conservative.

\textit{Experimental implications---}
Our analysis shows that the practical advantage of the critical protocol is particularly
pronounced in low-frequency sensing, where noise from the readout electronics cannot be neglected. In optical experiments,
electronic noise can  be made negligible by increasing
the local oscillator power~\cite{vahlbruch2016detection}.
In microwave experiments, however, the signal typically
requires amplification before mixing with the local oscillator,
making amplifier noise a central limitation to sensitivity.
Low-noise homodyne detection can be achieved using a
phase-sensitive parametric amplifier, which ideally amplifies
a single quadrature without adding noise, followed by noisier
cryogenic amplifiers~\cite{malnou2019squeezed,aumentado2020superconducting}.
The detection efficiency is then limited primarily by losses
preceding the parametric amplifier. For a representative
noise figure $q\simeq1.43$~\cite{malnou2019squeezed}, the critical protocol reaches approximately
$97\%$ of the bound for $\bar N=10^3$, whereas a linear
resonator cannot exceed $70\%$.

Remarkably, the critical protocol retains its advantage even
with conventional heterodyne readout, dispensing with the
need for phase-sensitive amplification. For instance, microwave
readout chains based on HEMT amplifiers typically exhibit
$q\simeq20$ to $40$~\cite{krantz2019quantum}.
Across this range, the critical protocol still reaches more
than $95\%$ of the bound for $\bar N=10^3$
(see \figref{fig:spectrum}(b)), whereas for a linear resonator
with frequency-independent $\eta$ and $\nth$, no input can
exceed a fraction $\approx1/q$ of the bound, corresponding
to only $2.5\%$ to $5\%$. Heterodyne detection offers the
additional advantage of shifting the spectral peak away
from zero frequency, thereby reducing sensitivity to $1/f$
noise and drift in the readout electronics~\cite{blais2021circuit}.


The linewidth can be extracted without prior
calibration of the detection chain. The peak height and
noise floor, which depend on the gain, efficiency, and
added noise, can be fitted simultaneously from the same
record, with a precision penalty that vanishes for large
$\bar N$~\cite{SM}. Even the choice of a nearly optimal
working point requires only a rough estimate of $q$.
Indeed, a fixed coupling $\gamma_m\simeq10^{-2}\gamma_l$
already yields nearly optimal performance over a broad
range of detector noise and photon numbers,
$\bar N\gtrsim10^3$ (see \figref{fig:spectrum}(b)).
In superconducting circuits, this coupling can be set
at fabrication through the coupling capacitance
~\cite{goppl2008coplanar}.


\textit{Conclusions.---}
We have established a practical metrological advantage of
critical sensing in the presence of detection imperfections.
While no input state allows a linear resonator to attain
the fundamental precision bound with imperfect detection,
a continuously-monitored parametric resonator operated near criticality can approach
it even in the presence of substantial detector noise.
This robustness originates from critical slowing down,
which concentrates the information in a narrow spectral
peak far above the noise floor. The critical linewidth enables parameter estimation without calibrating the detection chain.

The mechanism underlying this advantage extends beyond
the parametric resonator. Critical slowing down is a generic
feature of dissipative continuous phase transitions~\cite{Fazio2025,Sieberer25,Minganti2018},
where the slow relaxation of the order parameter gives
rise to a narrowing of its fluctuation spectrum. Whenever
the parameter of interest controls this relaxation rate,
the resulting linewidth provides a natural observable for
sensing that is intrinsically robust to detection imperfections.
This suggests a general route to noise-resilient critical
metrology, including in extended systems with local interactions.
Whether the fundamental precision bound can also be attained
in these systems remains an open question.

\textit{Acknowledgment---} R.D. acknowledges financial support from the Academy of Finland, grants no. 349199, 353832, and 368477. W.G. acknowledges financial support from the Alexander von Humboldt Foundation. 
S.F. acknowledges support from the PN-RIC project QUANTAS (Actions 1.1.2 SYNERGIA and 1.1.3b TESLA).

\textit{AI use disclosure---} The authors developed the mathematical arguments, designed the numerical tests, and drafted the manuscript with assistance from ChatGPT (GPT-6.3 Astra) and Claude (Opus 5.5). The authors maintained full oversight of the research and assume full responsibility for the results and conclusions.

\bibliography{references}

@article{Fazio2025,
  author  = {Fazio, Rosario and Keeling, Jonathan and Mazza, Leonardo and Schir{\`o}, Marco},
  title   = {Many-body open quantum systems},
  journal = {SciPost Phys. Lect. Notes},
  volume  = {99},
  year    = {2025},
  doi     = {10.21468/SciPostPhysLectNotes.99}
}

@article{Sieberer25,
  title = {Universality in driven open quantum matter},
  author = {Sieberer, Lukas M. and Buchhold, Michael and Marino, Jamir and Diehl, Sebastian},
  journal = {Rev. Mod. Phys.},
  volume = {97},
  issue = {2},
  pages = {025004},
  numpages = {66},
  year = {2025},
  month = {Jun},
  publisher = {American Physical Society},
  doi = {10.1103/RevModPhys.97.025004},
  url = {https://link.aps.org/doi/10.1103/RevModPhys.97.025004}
}

@article{Minganti2018,
  author  = {Minganti, F. and Biella, A. and Bartolo, N. and Ciuti, C.},
  title   = {Spectral theory of {L}iouvillians for dissipative phase transitions},
  journal = {Phys. Rev. A},
  volume  = {98},
  pages   = {042118},
  year    = {2018},
  doi     = {10.1103/PhysRevA.98.042118}
}

@article{Potts2025,
  author  = {Potts, C. A. and Dekker, R. C. and Deve, S.
             and Strijbis, E. W. and Steele, G. A.},
  title   = {Strong Intrinsic Longitudinal Coupling in Circuit Quantum Electrodynamics},
  journal = {Physical Review Letters},
  volume  = {134},
  pages   = {153603},
  year    = {2025},
  doi     = {10.1103/PhysRevLett.134.153603}
}

@article{barndorff2000fisher,
  author        = {Barndorff-Nielsen, O. E. and Gill, R. D.},
  title         = {Fisher information in quantum statistics},
  journal       = {J. Phys. A: Math. Gen.},
  volume        = {33},
  number        = {24},
  pages         = {4481--4490},
  year          = {2000},
  doi           = {10.1088/0305-4470/33/24/306}
}

@book{helstrom1976quantum,
  author        = {Helstrom, C. W.},
  title         = {Quantum Detection and Estimation Theory},
  publisher     = {Academic Press},
  address       = {New York},
  year          = {1976}
}

@misc{monras2013phase,
  author        = {Monras, Alex},
  title         = {Phase space formalism for quantum estimation of {G}aussian states},
  year          = {2013},
  archiveprefix = {arXiv},
  eprint        = {1303.3682},
}

@article{safranek2019estimation,
  author        = {{\v{S}}afr{\'a}nek, Dominik},
  title         = {Estimation of {G}aussian quantum states},
  journal       = {J. Phys. A: Math. Theor.},
  volume        = {52},
  number        = {3},
  pages         = {035304},
  year          = {2019},
  doi           = {10.1088/1751-8121/aaf068}
}

@article{garcia2012majorization,
  author        = {Garc{\'\i}a-Patr{\'o}n, Ra{\'u}l and Navarrete-Benlloch, Carlos and Lloyd, Seth and Shapiro, Jeffrey H. and Cerf, Nicolas J.},
  title         = {Majorization theory approach to the {G}aussian channel minimum entropy conjecture},
  journal       = {Phys. Rev. Lett.},
  volume        = {108},
  number        = {11},
  pages         = {110505},
  year          = {2012},
  doi           = {10.1103/PhysRevLett.108.110505}
}

@article{fujiwara2008fibre,
  author        = {Fujiwara, Akio and Imai, Hiroshi},
  title         = {A fibre bundle over manifolds of quantum channels and its application to quantum statistics},
  journal       = {J. Phys. A: Math. Theor.},
  volume        = {41},
  number        = {25},
  pages         = {255304},
  year          = {2008},
  doi           = {10.1088/1751-8113/41/25/255304}
}

@article{Bartolo16,
  author        = {Bartolo, Nicola and Minganti, Fabrizio and Casteels, Wim and Ciuti, Cristiano},
  title         = {Exact steady state of a {Kerr} resonator with one- and two-photon driving and dissipation: Controllable {Wigner}-function multimodality and dissipative phase transitions},
  journal       = {Phys. Rev. A},
  volume        = {94},
  number        = {3},
  pages         = {033841},
  year          = {2016},
  doi           = {10.1103/PhysRevA.94.033841}
}

@article{Peng19,
  author        = {Peng, Jie and Rico, Enrique and Zhong, Jianxin and Solano, Enrique and Egusquiza, I{\~n}igo L.},
  title         = {Unified superradiant phase transitions},
  journal       = {Phys. Rev. A},
  volume        = {100},
  number        = {6},
  pages         = {063820},
  year          = {2019},
  doi           = {10.1103/PhysRevA.100.063820}
}

@article{Kirton_review,
  author        = {Kirton, Peter and Roses, Mor M. and Keeling, Jonathan and Dalla Torre, Emanuele G.},
  title         = {Introduction to the {Dicke} Model: From Equilibrium to Nonequilibrium, and Vice Versa},
  journal       = {Adv. Quantum Technol.},
  volume        = {2},
  number        = {1--2},
  pages         = {1800043},
  year          = {2019},
  doi           = {10.1002/qute.201800043}
}

@article{Hwang15,
  author        = {Hwang, Myung-Joong and Puebla, Ricardo and Plenio, Martin B.},
  title         = {Quantum Phase Transition and Universal Dynamics in the {Rabi} Model},
  journal       = {Phys. Rev. Lett.},
  volume        = {115},
  number        = {18},
  pages         = {180404},
  year          = {2015},
  doi           = {10.1103/PhysRevLett.115.180404}
}

@article{Dusuel05,
  author        = {Dusuel, S{\'e}bastien and Vidal, Julien},
  title         = {Continuous unitary transformations and finite-size scaling exponents in the {Lipkin}-{Meshkov}-{Glick} model},
  journal       = {Phys. Rev. B},
  volume        = {71},
  number        = {22},
  pages         = {224420},
  year          = {2005},
  doi           = {10.1103/PhysRevB.71.224420}
}

@article{glaser1952some,
  author        = {Glaser, Donald A.},
  title         = {Some Effects of Ionizing Radiation on the Formation of Bubbles in Liquids},
  journal       = {Phys. Rev.},
  volume        = {87},
  number        = {4},
  pages         = {665},
  year          = {1952},
  doi           = {10.1103/PhysRev.87.665}
}

@article{irwin1995application,
  author        = {Irwin, K. D.},
  title         = {An application of electrothermal feedback for high resolution cryogenic particle detection},
  journal       = {Appl. Phys. Lett.},
  volume        = {66},
  number        = {15},
  pages         = {1998--2000},
  year          = {1995},
  doi           = {10.1063/1.113674}
}

@article{zanardi2008quantum,
  author        = {Zanardi, Paolo and Paris, Matteo G. A. and Campos Venuti, Lorenzo},
  title         = {Quantum criticality as a resource for quantum estimation},
  journal       = {Phys. Rev. A},
  volume        = {78},
  number        = {4},
  pages         = {042105},
  year          = {2008},
  doi           = {10.1103/PhysRevA.78.042105}
}

@article{rams2018limits,
  author        = {Rams, M. M. and Sierant, P. and Dutta, O. and Horodecki, P. and Zakrzewski, J.},
  title         = {At the limits of criticality-based quantum metrology: Apparent super-{H}eisenberg scaling revisited},
  journal       = {Phys. Rev. X},
  volume        = {8},
  number        = {2},
  pages         = {021022},
  year          = {2018},
  doi           = {10.1103/PhysRevX.8.021022}
}

@article{montenegro2025review,
  author        = {Montenegro, Victor and Mukhopadhyay, Chiranjib and Yousefjani, Rozhin and Sarkar, Saubhik and Mishra, Utkarsh and Paris, Matteo G. A. and Bayat, Abolfazl},
  title         = {Review: Quantum metrology and sensing with many-body systems},
  journal       = {Phys. Rep.},
  volume        = {1134},
  pages         = {1--62},
  year          = {2025},
  doi           = {10.1016/j.physrep.2025.05.005}
}

@article{mihailescu2026critical,
  author        = {Mihailescu, George and Alushi, Uesli and Di Candia, Roberto and Felicetti, Simone and Gietka, Karol},
  title         = {Critical quantum sensing: A tutorial on parameter estimation near quantum phase transitions},
  journal       = {PRX Quantum},
  volume        = {7},
  number        = {2},
  pages         = {020201},
  year          = {2026},
  doi           = {10.1103/v7mf-yh8n}
}

@article{garbe2020critical,
  author        = {Garbe, L. and Bina, M. and Keller, A. and Paris, M. G. A. and Felicetti, S.},
  title         = {Critical quantum metrology with a finite-component quantum phase transition},
  journal       = {Phys. Rev. Lett.},
  volume        = {124},
  number        = {12},
  pages         = {120504},
  year          = {2020},
  doi           = {10.1103/PhysRevLett.124.120504}
}

@article{chu2021dynamic,
  author        = {Chu, Y. and Zhang, S. and Yu, B. and Cai, J.},
  title         = {Dynamic framework for criticality-enhanced quantum sensing},
  journal       = {Phys. Rev. Lett.},
  volume        = {126},
  number        = {1},
  pages         = {010502},
  year          = {2021},
  doi           = {10.1103/PhysRevLett.126.010502}
}

@article{garbe2022critical,
  author        = {Garbe, L. and Abah, O. and Felicetti, S. and Puebla, R.},
  title         = {Critical quantum metrology with fully-connected models: from {H}eisenberg to {K}ibble--{Z}urek scaling},
  journal       = {Quantum Sci. Technol.},
  volume        = {7},
  number        = {3},
  pages         = {035010},
  year          = {2022},
  doi           = {10.1088/2058-9565/ac6ca5}
}

@article{di2023critical,
  author        = {Di Candia, R. and Minganti, F. and Petrovnin, K. V. and Paraoanu, G. S. and Felicetti, S.},
  title         = {Critical parametric quantum sensing},
  journal       = {npj Quantum Inf.},
  volume        = {9},
  number        = {1},
  pages         = {23},
  year          = {2023},
  doi           = {10.1038/s41534-023-00690-z}
}

@article{fernandez2017quantum,
  author        = {Fern{\'a}ndez-Lorenzo, Samuel and Porras, Diego},
  title         = {Quantum sensing close to a dissipative phase transition: Symmetry breaking and criticality as metrological resources},
  journal       = {Phys. Rev. A},
  volume        = {96},
  number        = {1},
  pages         = {013817},
  year          = {2017},
  doi           = {10.1103/PhysRevA.96.013817}
}

@article{heugel2019quantum,
  author        = {Heugel, Toni L. and Biondi, Matteo and Zilberberg, Oded and Chitra, R.},
  title         = {Quantum Transducer Using a Parametric Driven-Dissipative Phase Transition},
  journal       = {Phys. Rev. Lett.},
  volume        = {123},
  number        = {17},
  pages         = {173601},
  year          = {2019},
  doi           = {10.1103/PhysRevLett.123.173601}
}

@article{ilias2022criticality,
  author        = {Ilias, T. and Yang, D. and Huelga, S. F. and Plenio, M. B.},
  title         = {Criticality-enhanced quantum sensing via continuous measurement},
  journal       = {PRX Quantum},
  volume        = {3},
  number        = {1},
  pages         = {010354},
  year          = {2022},
  doi           = {10.1103/PRXQuantum.3.010354}
}

@article{zhang2025enhancing,
  author        = {Zhang, Cheng and Cirio, Mauro and Li, Xin-Qi and Liang, Pengfei},
  title         = {Critical quantum sensing via backaction-evading continuous measurement},
  journal       = {Phys. Rev. A},
  volume        = {114},
  number        = {4},
  pages         = {042612},
  year          = {2026},
  doi           = {10.1103/hv4d-zwg1}
}

@article{zhang2026criticality,
  author        = {Zhang, Cheng and Cirio, Mauro and Li, Xin-Qi and Liang, Pengfei},
  title         = {Criticality-enhanced adaptive frequency sensing with a monitored {Kerr} parametric oscillator via an extended {Kalman} filter},
  journal       = {Phys. Rev. A},
  volume        = {114},
  number        = {6},
  pages         = {062604},
  year          = {2026},
  doi           = {10.1103/5796-7vld}
}

@article{liu2021experimental,
  author        = {Liu, Ran and Chen, Yu and Jiang, Min and Yang, Xiaodong and Wu, Ze and Li, Yuchen and Yuan, Haidong and Peng, Xinhua and Du, Jiangfeng},
  title         = {Experimental critical quantum metrology with the {H}eisenberg scaling},
  journal       = {npj Quantum Inf.},
  volume        = {7},
  number        = {1},
  pages         = {170},
  year          = {2021},
  doi           = {10.1038/s41534-021-00507-x}
}

@article{ding2022enhanced,
  author        = {Ding, Dong-Sheng and Liu, Zong-Kai and Shi, Bao-Sen and Guo, Guang-Can and M{\o}lmer, Klaus and Adams, Charles S.},
  title         = {Enhanced metrology at the critical point of a many-body {R}ydberg atomic system},
  journal       = {Nat. Phys.},
  volume        = {18},
  number        = {12},
  pages         = {1447--1452},
  year          = {2022},
  doi           = {10.1038/s41567-022-01777-8}
}

@article{beaulieu2025criticality,
  author        = {Beaulieu, G. and Minganti, F. and Frasca, S. and Scigliuzzo, M. and Felicetti, S. and Di Candia, R. and Scarlino, P.},
  title         = {Criticality-enhanced quantum sensing with a parametric superconducting resonator},
  journal       = {PRX Quantum},
  volume        = {6},
  number        = {2},
  pages         = {020301},
  year          = {2025},
  doi           = {10.1103/PRXQuantum.6.020301}
}

@article{gietka2021adiabatic,
  author        = {Gietka, Karol and Metz, Friederike and Keller, Tim and Li, Jing},
  title         = {Adiabatic critical quantum metrology cannot reach the {H}eisenberg limit even when shortcuts to adiabaticity are applied},
  journal       = {Quantum},
  volume        = {5},
  pages         = {489},
  year          = {2021},
  doi           = {10.22331/q-2021-07-01-489}
}

@article{gorecki2025interplay,
  author        = {G{\'o}recki, W. and Albarelli, F. and Felicetti, S. and Di Candia, R. and Maccone, L.},
  title         = {Interplay between time and energy in bosonic noisy quantum metrology},
  journal       = {PRX Quantum},
  volume        = {6},
  number        = {2},
  pages         = {020351},
  year          = {2025},
  doi           = {10.1103/PRXQuantum.6.020351}
}

@article{demkowicz2017adaptive,
  author        = {Demkowicz-Dobrza{\'n}ski, R. and Czajkowski, J. and Sekatski, P.},
  title         = {Adaptive quantum metrology under general {M}arkovian noise},
  journal       = {Phys. Rev. X},
  volume        = {7},
  number        = {4},
  pages         = {041009},
  year          = {2017},
  doi           = {10.1103/PhysRevX.7.041009}
}

@article{alushi2024optimality,
  author        = {Alushi, U. and G{\'o}recki, W. and Felicetti, S. and Di Candia, R.},
  title         = {Optimality and noise resilience of critical quantum sensing},
  journal       = {Phys. Rev. Lett.},
  volume        = {133},
  number        = {4},
  pages         = {040801},
  year          = {2024},
  doi           = {10.1103/PhysRevLett.133.040801}
}

@article{gorecki2026time,
  author        = {G{\'o}recki, W. and Felicetti, S. and Maccone, L. and Di Candia, R.},
  title         = {Time correlations from steady-state expectation values},
  journal       = {Phys. Rev. Lett.},
  volume        = {137},
  number        = {9},
  pages         = {090401},
  year          = {2026},
  doi           = {10.1103/24zv-dwcj}
}

@misc{blinova2026critical,
  author        = {Blinova, Polina and Wang, Kai},
  title         = {Quantum limits of critical sensing from emitted fields},
  year          = {2026},
  archiveprefix = {arXiv},
  eprint        = {2609.15974},
}

@article{frerot2018quantum,
  author        = {Fr{\'e}rot, Ir{\'e}n{\'e}e and Roscilde, Tommaso},
  title         = {Quantum Critical Metrology},
  journal       = {Phys. Rev. Lett.},
  volume        = {121},
  number        = {2},
  pages         = {020402},
  year          = {2018},
  doi           = {10.1103/PhysRevLett.121.020402}
}

@article{escher2011general,
  author        = {Escher, B. M. and de Matos Filho, R. L. and Davidovich, L.},
  title         = {General framework for estimating the ultimate precision limit in noisy quantum-enhanced metrology},
  journal       = {Nat. Phys.},
  volume        = {7},
  number        = {5},
  pages         = {406--411},
  year          = {2011},
  doi           = {10.1038/nphys1958}
}

@article{demkowicz2012elusive,
  author        = {Demkowicz-Dobrza{\'n}ski, R. and Ko{\l}ody{\'n}ski, J. and Gu{\c{t}}{\u{a}}, M.},
  title         = {The elusive {H}eisenberg limit in quantum-enhanced metrology},
  journal       = {Nat. Commun.},
  volume        = {3},
  number        = {1},
  pages         = {1063},
  year          = {2012},
  doi           = {10.1038/ncomms2067}
}

@article{zhou2018achieving,
  author        = {Zhou, S. and Zhang, M. and Preskill, J. and Jiang, L.},
  title         = {Achieving the {H}eisenberg limit in quantum metrology using quantum error correction},
  journal       = {Nat. Commun.},
  volume        = {9},
  number        = {1},
  pages         = {78},
  year          = {2018},
  doi           = {10.1038/s41467-017-02510-3}
}

@article{len2022quantum,
  author        = {Len, Y. L. and Gefen, T. and Retzker, A. and Ko{\l}ody{\'n}ski, J.},
  title         = {Quantum metrology with imperfect measurements},
  journal       = {Nat. Commun.},
  volume        = {13},
  number        = {1},
  pages         = {6971},
  year          = {2022},
  doi           = {10.1038/s41467-022-33563-8}
}

@article{clerk2010introduction,
  author        = {Clerk, A. A. and Devoret, M. H. and Girvin, S. M. and Marquardt, Florian and Schoelkopf, R. J.},
  title         = {Introduction to quantum noise, measurement, and amplification},
  journal       = {Rev. Mod. Phys.},
  volume        = {82},
  number        = {2},
  pages         = {1155--1208},
  year          = {2010},
  doi           = {10.1103/RevModPhys.82.1155}
}

@article{caves1982quantum,
  author        = {Caves, Carlton M.},
  title         = {Quantum limits on noise in linear amplifiers},
  journal       = {Phys. Rev. D},
  volume        = {26},
  number        = {8},
  pages         = {1817--1839},
  year          = {1982},
  doi           = {10.1103/PhysRevD.26.1817}
}

@incollection{demkowicz2015quantum,
  author        = {Demkowicz-Dobrza{\'n}ski, R. and Jarzyna, M. and Ko{\l}ody{\'n}ski, J.},
  title         = {Quantum limits in optical interferometry},
  booktitle     = {Progress in Optics},
  editor        = {Wolf, E.},
  volume        = {60},
  pages         = {345--435},
  publisher     = {Elsevier},
  year          = {2015},
  doi           = {10.1016/bs.po.2015.02.003}
}

@article{demkowicz2013fundamental,
  author        = {Demkowicz-Dobrza{\'n}ski, Rafa{\l} and Banaszek, Konrad and Schnabel, Roman},
  title         = {Fundamental quantum interferometry bound for the squeezed-light-enhanced gravitational-wave detector {GEO} 600},
  journal       = {Phys. Rev. A},
  volume        = {88},
  number        = {4},
  pages         = {041802(R)},
  year          = {2013},
  doi           = {10.1103/PhysRevA.88.041802}
}

@article{zhou2023optimal,
  author        = {Zhou, S. and Michalakis, S. and Gefen, T.},
  title         = {Optimal protocols for quantum metrology with noisy measurements},
  journal       = {PRX Quantum},
  volume        = {4},
  number        = {4},
  pages         = {040305},
  year          = {2023},
  doi           = {10.1103/PRXQuantum.4.040305}
}

@article{frascella2021overcoming,
  author        = {Frascella, G. and Agne, S. and Khalili, F. Ya. and Chekhova, M. V.},
  title         = {Overcoming detection loss and noise in squeezing-based optical sensing},
  journal       = {npj Quantum Inf.},
  volume        = {7},
  number        = {1},
  pages         = {72},
  year          = {2021},
  doi           = {10.1038/s41534-021-00407-0}
}

@article{chu2023strong,
  author        = {Chu, Yaoming and Li, Xiangbei and Cai, Jianming},
  title         = {Strong Quantum Metrological Limit from Many-Body Physics},
  journal       = {Phys. Rev. Lett.},
  volume        = {130},
  number        = {17},
  pages         = {170801},
  year          = {2023},
  doi           = {10.1103/PhysRevLett.130.170801}
}

@article{garbe2022exponential,
  author        = {Garbe, Louis and Abah, Obinna and Felicetti, Simone and Puebla, Ricardo},
  title         = {Exponential time-scaling of estimation precision by reaching a quantum critical point},
  journal       = {Phys. Rev. Research},
  volume        = {4},
  number        = {4},
  pages         = {043061},
  year          = {2022},
  doi           = {10.1103/PhysRevResearch.4.043061}
}

@article{alushi2025collective,
  author        = {Alushi, Uesli and Coppo, Alessandro and Brosco, Valentina and Di Candia, Roberto and Felicetti, Simone},
  title         = {Collective quantum enhancement in critical quantum sensing},
  journal       = {Commun. Phys.},
  volume        = {8},
  number        = {1},
  pages         = {74},
  year          = {2025},
  doi           = {10.1038/s42005-025-01975-9}
}

@article{montenegro2021global,
  author        = {Montenegro, Victor and Mishra, Utkarsh and Bayat, Abolfazl},
  title         = {Global Sensing and Its Impact for Quantum Many-Body Probes with Criticality},
  journal       = {Phys. Rev. Lett.},
  volume        = {126},
  number        = {20},
  pages         = {200501},
  year          = {2021},
  doi           = {10.1103/PhysRevLett.126.200501}
}

@article{he2023stark,
  author        = {He, Xingjian and Yousefjani, Rozhin and Bayat, Abolfazl},
  title         = {{Stark} Localization as a Resource for Weak-Field Sensing with Super-{H}eisenberg Precision},
  journal       = {Phys. Rev. Lett.},
  volume        = {131},
  number        = {1},
  pages         = {010801},
  year          = {2023},
  doi           = {10.1103/PhysRevLett.131.010801}
}

@misc{yu2025experimental,
  author        = {Yu, Yefei and Liu, Ran and Xue, Guangming and Yang, Chuhong and Wang, Chenlu and Zhang, Jingning and Cui, Jiangyu and Yang, Xiaodong and Li, Jun and Han, Jiaxiu and Yu, Haifeng},
  title         = {Experimental Realization of Criticality-Enhanced Global Quantum Sensing via Non-Equilibrium Dynamics},
  year          = {2025},
  archiveprefix = {arXiv},
  eprint        = {2501.04955},
}

@article{gyhm2026fundamental,
  author        = {Gyhm, Ju-Yeon and Kwon, Hyukjoon and Hwang, Myung-Joong},
  title         = {Fundamental scaling limit in critical quantum metrology},
  journal       = {Phys. Rev. Research},
  volume        = {8},
  number        = {3},
  pages         = {033004},
  year          = {2026},
  doi           = {10.1103/xwlk-2zfp}
}

@article{ilias2024criticality,
  author        = {Ilias, Theodoros and Yang, Dayou and Huelga, Susana F. and Plenio, Martin B.},
  title         = {Criticality-enhanced electric field gradient sensor with single trapped ions},
  journal       = {npj Quantum Inf.},
  volume        = {10},
  number        = {1},
  pages         = {36},
  year          = {2024},
  doi           = {10.1038/s41534-024-00833-w}
}

@article{lsc2011gravitational,
  author        = {{LIGO Scientific Collaboration}},
  title         = {A gravitational wave observatory operating beyond the quantum shot-noise limit},
  journal       = {Nat. Phys.},
  volume        = {7},
  number        = {12},
  pages         = {962--965},
  year          = {2011},
  doi           = {10.1038/nphys2083}
}

@article{aasi2013enhanced,
  author        = {Aasi, J. and others},
  collaboration = {LIGO Scientific Collaboration},
  title         = {Enhanced sensitivity of the {LIGO} gravitational wave detector by using squeezed states of light},
  journal       = {Nat. Photonics},
  volume        = {7},
  number        = {8},
  pages         = {613--619},
  year          = {2013},
  doi           = {10.1038/nphoton.2013.177}
}

@article{tse2019quantum,
  author        = {Tse, M. and others},
  title         = {Quantum-Enhanced Advanced {LIGO} Detectors in the Era of Gravitational-Wave Astronomy},
  journal       = {Phys. Rev. Lett.},
  volume        = {123},
  number        = {23},
  pages         = {231107},
  year          = {2019},
  doi           = {10.1103/PhysRevLett.123.231107}
}

@article{hatridge2011dispersive,
  author        = {Hatridge, M. and Vijay, R. and Slichter, D. H. and Clarke, J. and Siddiqi, I.},
  title         = {Dispersive magnetometry with a quantum limited {SQUID} parametric amplifier},
  journal       = {Phys. Rev. B},
  volume        = {83},
  number        = {13},
  pages         = {134501},
  year          = {2011},
  doi           = {10.1103/PhysRevB.83.134501}
}

@article{levenson2013dispersive,
  author        = {Levenson-Falk, E. M. and Vijay, R. and Antler, N. and Siddiqi, I.},
  title         = {A dispersive nano{SQUID} magnetometer for ultra-low noise, high bandwidth flux detection},
  journal       = {Supercond. Sci. Technol.},
  volume        = {26},
  number        = {5},
  pages         = {055015},
  year          = {2013},
  doi           = {10.1088/0953-2048/26/5/055015}
}

@article{aspelmeyer2014cavity,
  author        = {Aspelmeyer, M. and Kippenberg, T. J. and Marquardt, F.},
  title         = {Cavity optomechanics},
  journal       = {Rev. Mod. Phys.},
  volume        = {86},
  number        = {4},
  pages         = {1391--1452},
  year          = {2014},
  doi           = {10.1103/RevModPhys.86.1391}
}

@article{luomahaara2014kinetic,
  author        = {Luomahaara, J. and Vesterinen, V. and Gr{\"o}nberg, L. and Hassel, J.},
  title         = {Kinetic inductance magnetometer},
  journal       = {Nat. Commun.},
  volume        = {5},
  number        = {1},
  pages         = {4872},
  year          = {2014},
  doi           = {10.1038/ncomms5872}
}

@article{blais2021circuit,
  author        = {Blais, A. and Grimsmo, A. L. and Girvin, S. M. and Wallraff, A.},
  title         = {Circuit quantum electrodynamics},
  journal       = {Rev. Mod. Phys.},
  volume        = {93},
  number        = {2},
  pages         = {025005},
  year          = {2021},
  doi           = {10.1103/RevModPhys.93.025005}
}

@article{beaulieu2026fast,
  author        = {Beaulieu, G. and Chen, J.-Z. and Scigliuzzo, M. and Benhayoune-Khadraoui, O. and Chapple, A. A. and Spring, P. A. and Blais, A. and Scarlino, P.},
  title         = {Fast, high-fidelity transmon readout with intrinsic {P}urcell protection via nonperturbative cross-{K}err coupling},
  journal       = {PRX Quantum},
  volume        = {7},
  number        = {3},
  pages         = {033017},
  year          = {2026},
  doi           = {10.1103/m348-gy75}
}

@article{frasca2024three,
  author        = {Frasca, S. and Roy, C. and Beaulieu, G. and Scarlino, P.},
  title         = {Three-wave-mixing quantum-limited kinetic inductance parametric amplifier operating at 6 {T} near 1 {K}},
  journal       = {Phys. Rev. Applied},
  volume        = {21},
  number        = {2},
  pages         = {024011},
  year          = {2024},
  doi           = {10.1103/PhysRevApplied.21.024011}
}

@article{baumann2010dicke,
  author        = {Baumann, K. and Guerlin, C. and Brennecke, F. and Esslinger, T.},
  title         = {{Dicke} quantum phase transition with a superfluid gas in an optical cavity},
  journal       = {Nature},
  volume        = {464},
  number        = {7293},
  pages         = {1301--1306},
  year          = {2010},
  doi           = {10.1038/nature09009}
}

@article{cai2021observation,
  author        = {Cai, M.-L. and Liu, Z.-D. and Zhao, W.-D. and Wu, Y.-K. and Mei, Q.-X. and Jiang, Y. and He, L. and Zhang, X. and Zhou, Z.-C. and Duan, L.-M.},
  title         = {Observation of a quantum phase transition in the quantum {R}abi model with a single trapped ion},
  journal       = {Nat. Commun.},
  volume        = {12},
  number        = {1},
  pages         = {1126},
  year          = {2021},
  doi           = {10.1038/s41467-021-21425-8}
}

@article{vahlbruch2016detection,
  author        = {Vahlbruch, H. and Mehmet, M. and Danzmann, K. and Schnabel, R.},
  title         = {Detection of 15 d{B} squeezed states of light and their application for the absolute calibration of photoelectric quantum efficiency},
  journal       = {Phys. Rev. Lett.},
  volume        = {117},
  number        = {11},
  pages         = {110801},
  year          = {2016},
  doi           = {10.1103/PhysRevLett.117.110801}
}

@article{schnabel2017squeezed,
  author        = {Schnabel, R.},
  title         = {Squeezed states of light and their applications in laser interferometers},
  journal       = {Phys. Rep.},
  volume        = {684},
  pages         = {1--51},
  year          = {2017},
  doi           = {10.1016/j.physrep.2017.04.001}
}

@misc{fnhomodyne,
  note          = {In Ref.~\cite{gorecki2025interplay}, the optimality of the coherent input was shown for photodetection of the output field. In the Supplemental Material~\cite{SM}, we show that homodyne detection is optimal as well. Note that a coherent state of the input field $\cin$ with amplitude $\alpha$ is equivalent to the linear drive $H_{\rm d}=i\sqrt{\gamma_{\rm m}}(\alpha a^\dagger-\alpha^*a)$ with $\cin$ in the vacuum~\cite{mollow1975pure,combes2017slh}.}
}

@article{malnou2019squeezed,
  author        = {Malnou, M. and Palken, D. A. and Brubaker, B. M. and Vale, Leila R. and Hilton, Gene C. and Lehnert, K. W.},
  title         = {Squeezed Vacuum Used to Accelerate the Search for a Weak Classical Signal},
  journal       = {Phys. Rev. X},
  volume        = {9},
  number        = {2},
  pages         = {021023},
  year          = {2019},
  doi           = {10.1103/PhysRevX.9.021023}
}

@article{aumentado2020superconducting,
  author        = {Aumentado, J.},
  title         = {Superconducting Parametric Amplifiers: The State of the Art in {J}osephson Parametric Amplifiers},
  journal       = {IEEE Microw. Mag.},
  volume        = {21},
  number        = {8},
  pages         = {45--59},
  year          = {2020},
  doi           = {10.1109/MMM.2020.2993476}
}

@article{leonhardt1994high,
  author        = {Leonhardt, U. and Paul, H.},
  title         = {High-Accuracy Optical Homodyne Detection with Low-Efficiency Detectors: ``{P}reamplification'' from Antisqueezing},
  journal       = {Phys. Rev. Lett.},
  volume        = {72},
  number        = {26},
  pages         = {4086--4089},
  year          = {1994},
  doi           = {10.1103/PhysRevLett.72.4086}
}

@article{krantz2019quantum,
  author        = {Krantz, P. and Kjaergaard, M. and Yan, F. and Orlando, T. P. and Gustavsson, S. and Oliver, W. D.},
  title         = {A quantum engineer's guide to superconducting qubits},
  journal       = {Appl. Phys. Rev.},
  volume        = {6},
  number        = {2},
  pages         = {021318},
  year          = {2019},
  doi           = {10.1063/1.5089550}
}

@article{goppl2008coplanar,
  author        = {G{\"o}ppl, M. and Fragner, A. and Baur, M. and Bianchetti, R. and Filipp, S. and Fink, J. M. and Leek, P. J. and Puebla, G. and Steffen, L. and Wallraff, A.},
  title         = {Coplanar waveguide resonators for circuit quantum electrodynamics},
  journal       = {J. Appl. Phys.},
  volume        = {104},
  number        = {11},
  pages         = {113904},
  year          = {2008},
  doi           = {10.1063/1.3010859}
}

@article{zhong2013squeezing,
  author        = {Zhong, L. and Menzel, E. P. and Di Candia, R. and Eder, P. and Ihmig, M. and Baust, A. and Haeberlein, M. and Hoffmann, E. and Inomata, K. and Yamamoto, T. and Nakamura, Y. and Solano, E. and Deppe, F. and Marx, A. and Gross, R.},
  title         = {Squeezing with a flux-driven {J}osephson parametric amplifier},
  journal       = {New J. Phys.},
  volume        = {15},
  number        = {12},
  pages         = {125013},
  year          = {2013},
  doi           = {10.1088/1367-2630/15/12/125013}
}

@article{beaulieu2025observation,
  author        = {Beaulieu, G. and Minganti, F. and Frasca, S. and Savona, V. and Felicetti, S. and Di Candia, R. and Scarlino, P.},
  title         = {Observation of first- and second-order dissipative phase transitions in a two-photon driven {K}err resonator},
  journal       = {Nat. Commun.},
  volume        = {16},
  number        = {1},
  pages         = {1954},
  year          = {2025},
  doi           = {10.1038/s41467-025-56830-w}
}

@book{walls2007quantum,
  author        = {Walls, D. F. and Milburn, G. J.},
  title         = {Quantum Optics},
  edition       = {2nd},
  publisher     = {Springer},
  address       = {Berlin, Heidelberg},
  year          = {2008},
  doi           = {10.1007/978-3-540-28574-8}
}

@article{wan2022bounds,
  author        = {Wan, K. and Lasenby, R.},
  title         = {Bounds on adaptive quantum metrology under {M}arkovian noise},
  journal       = {Phys. Rev. Research},
  volume        = {4},
  number        = {3},
  pages         = {033092},
  year          = {2022},
  doi           = {10.1103/PhysRevResearch.4.033092}
}

@misc{SM,
  note          = {See Supplemental Material for the derivation details}
}

@article{whittle1953estimation,
  author        = {Whittle, P.},
  title         = {Estimation and information in stationary time series},
  journal       = {Ark. Mat.},
  volume        = {2},
  number        = {5},
  pages         = {423--434},
  year          = {1953},
  doi           = {10.1007/BF02590998}
}

@article{gardiner1985input,
  author        = {Gardiner, C. W. and Collett, M. J.},
  title         = {Input and output in damped quantum systems: Quantum stochastic differential equations and the master equation},
  journal       = {Phys. Rev. A},
  volume        = {31},
  number        = {6},
  pages         = {3761--3774},
  year          = {1985},
  doi           = {10.1103/PhysRevA.31.3761}
}

@article{braunstein1994statistical,
  author        = {Braunstein, S. L. and Caves, C. M.},
  title         = {Statistical distance and the geometry of quantum states},
  journal       = {Phys. Rev. Lett.},
  volume        = {72},
  number        = {22},
  pages         = {3439--3443},
  year          = {1994},
  doi           = {10.1103/PhysRevLett.72.3439}
}

@article{gagatsos2017bounding,
  author        = {Gagatsos, C. N. and Bash, B. A. and Guha, S. and Datta, A.},
  title         = {Bounding the quantum limits of precision for phase estimation with loss and thermal noise},
  journal       = {Phys. Rev. A},
  volume        = {96},
  number        = {6},
  pages         = {062306},
  year          = {2017},
  doi           = {10.1103/PhysRevA.96.062306}
}

@article{carmon2004dynamical,
  author        = {Carmon, T. and Yang, L. and Vahala, K. J.},
  title         = {Dynamical thermal behavior and thermal self-stability of microcavities},
  journal       = {Opt. Express},
  volume        = {12},
  number        = {20},
  pages         = {4742},
  year          = {2004},
  doi           = {10.1364/OPEX.12.004742}
}

@article{taylor2013biological,
  author        = {Taylor, M. A. and Janousek, J. and Daria, V. and Knittel, J. and Hage, B. and Bachor, H.-A. and Bowen, W. P.},
  title         = {Biological measurement beyond the quantum limit},
  journal       = {Nat. Photonics},
  volume        = {7},
  number        = {3},
  pages         = {229--233},
  year          = {2013},
  doi           = {10.1038/nphoton.2012.346}
}

@article{sank2016measurement,
  author        = {Sank, Daniel and Chen, Zijun and Khezri, Mostafa and Kelly, J. and Barends, R. and Campbell, B. and Chen, Y. and Chiaro, B. and Dunsworth, A. and Fowler, A. and Jeffrey, E. and Lucero, E. and Megrant, A. and Mutus, J. and Neeley, M. and Neill, C. and O'Malley, P. J. J. and Quintana, C. and Roushan, P. and Vainsencher, A. and White, T. and Wenner, J. and Korotkov, Alexander N. and Martinis, John M.},
  title         = {Measurement-induced state transitions in a superconducting qubit: Beyond the rotating wave approximation},
  journal       = {Phys. Rev. Lett.},
  volume        = {117},
  number        = {19},
  pages         = {190503},
  year          = {2016},
  doi           = {10.1103/PhysRevLett.117.190503}
}

@article{mihailescu2025uncertain,
  author        = {Mihailescu, G. and Campbell, S. and Gietka, K.},
  title         = {Uncertain quantum critical metrology: From single to multi parameter sensing},
  journal       = {Phys. Rev. A},
  volume        = {111},
  number        = {5},
  pages         = {052621},
  year          = {2025},
  doi           = {10.1103/PhysRevA.111.052621}
}

@article{mollow1975pure,
  author        = {Mollow, B. R.},
  title         = {Pure-state analysis of resonant light scattering: Radiative damping, saturation, and multiphoton effects},
  journal       = {Phys. Rev. A},
  volume        = {12},
  number        = {5},
  pages         = {1919--1943},
  year          = {1975},
  doi           = {10.1103/PhysRevA.12.1919}
}

@article{combes2017slh,
  author        = {Combes, J. and Kerckhoff, J. and Sarovar, M.},
  title         = {The {SLH} framework for modeling quantum input-output networks},
  journal       = {Adv. Phys.: X},
  volume        = {2},
  number        = {3},
  pages         = {784--888},
  year          = {2017},
  doi           = {10.1080/23746149.2017.1343097}
}

@article{dallarno2010purification,
  author        = {Dall'Arno, M. and D'Ariano, G. M. and Sacchi, M. F.},
  title         = {Purification of Noisy Quantum Measurements},
  journal       = {Phys. Rev. A},
  volume        = {82},
  number        = {4},
  pages         = {042315},
  year          = {2010},
  doi           = {10.1103/PhysRevA.82.042315}
}

@article{OConnor2026d,
  title = {Attaining Quantum Sensing Enhancement from Monitored Dissipative Time Crystals},
  author = {O'Connor, Eoin and Montenegro, Victor and Albarelli, Francesco and Paris, Matteo G. A. and Bayat, Abolfazl and Genoni, Marco G.},
  year = 2026,
  month = sep,
  journal = {npj Quantum Inf.},
  volume = {12},
  number = {1},
  pages = {218},
  publisher = {Nature Publishing Group},
  doi = {10.1038/s41534-026-01331-x},
}

@misc{Albarelli2026a,
  title = {Efficient Evaluation of Fundamental Sensitivity Limits and Full Counting Statistics for Continuously Monitored {{Gaussian}} Quantum Systems},
  author = {Albarelli, Francesco and Genoni, Marco G.},
  year = 2026,
  month = oct,
  eprint = {2602.23304},
  archiveprefix = {arXiv}
}

@misc{Gardner2026a,
  title = {Stochastic Signal Sensing with Finite Energy and Dead Time at the Fundamental Quantum Limit},
  author = {Gardner, James W. and Gefen, Tuvia and Fadel, Matteo},
  year = 2026,
  month = jun,
  number = {arXiv:2606.18133},
  eprint = {2606.18133},
  publisher = {arXiv},
  doi = {10.48550/arXiv.2606.18133},
  url = {http://arxiv.org/abs/2606.18133},
  urldate = {2026-07-05},
  archiveprefix = {arXiv}
}

\clearpage
\makeatletter
\let\author\frontmatter@author
\renewcommand\affiliation{\move@AU\move@AF\begingroup\cat@comma@active\@affiliation}
\let\maketitle\frontmatter@maketitle
\frontmatter@init
\makeatother

\title{Supplemental Material for ``Criticality enables optimal quantum sensing with noisy detectors''}
\author{Wojciech G{\'o}recki\,
\orcidlink{0000-0001-9912-9186}}
\affiliation{Freie Universit{\"a}t Berlin, Fachbereich Physik and Dahlem
Center for Complex Quantum Systems, Arnimallee 14, 14195 Berlin, Germany}
\author{Francesco Albarelli\,
\orcidlink{0000-0001-5775-168X}}
\affiliation{Università di Parma, Dipartimento di Scienze Matematiche, Fisiche e Informatiche, I-43124 Parma, Italy}
\affiliation{INFN—Sezione di Milano-Bicocca, Gruppo Collegato di Parma, I-43124 Parma, Italy}
\author{Simone Felicetti\,
\orcidlink{0000-0003-0447-5380}}
\affiliation{Institute for Complex Systems, National Research Council (ISC-CNR), Via dei Taurini 19, 00185 Rome, Italy}
\affiliation{Physics Department, Sapienza University, P.le A. Moro 2, 00185 Rome, Italy}
\author{Roberto Di Candia\,
\orcidlink{0000-0001-9087-2125}}
\affiliation{Department of Information and Communications Engineering, Aalto University, Espoo, 02150 Finland}
\affiliation{Dip. Fisica, University of Pavia, via Bassi 6, I-27100 Pavia, Italy}
{\renewcommand{\label}[1]{}\maketitle} 

\setcounter{equation}{0}
\setcounter{figure}{0}
\setcounter{table}{0}
\setcounter{section}{0}
\renewcommand{\theequation}{S\arabic{equation}}
\renewcommand{\thefigure}{S\arabic{figure}}
\renewcommand{\thetable}{S\arabic{table}}
\renewcommand{\thesection}{SM\arabic{section}}
\setcounter{secnumdepth}{3} 
\renewcommand{\theHequation}{S\arabic{equation}}
\renewcommand{\theHfigure}{S\arabic{figure}}
\renewcommand{\theHtable}{S\arabic{table}}
\renewcommand{\theHsection}{SM\arabic{section}}

\renewcommand{\eqref}[1]{\textup{(\ref{#1})}}
\newcommand{\mref}[1]{(\ref{#1})}
\newcommand{\mfig}[1]{\ref{#1}}
\providecommand{\bin}{b_{\rm in}}
\providecommand{\ain}{a_{\rm in}}
\raggedbottom

\tableofcontents
\vspace{\baselineskip}

This Supplement derives the results stated in the main text. Section~\ref{sec:tools} recalls the model and introduces the mathematical formalism we work with. Section~\ref{sec:coherent} treats the linear resonator, first with a coherent drive and then with an arbitrary input, for which it proves the bound \mref{eq:etabound}, including a formal treatment of the finite duration of the protocol, and shows that a displaced squeezed input nearly attains it. Section~\ref{sec:critical} derives the results for the critical resonator from the model, including its robustness to a frequency-dependent detector, to an error in the phase of the local oscillator, and to an unknown gain and noise of the detection chain. We use the notation of the main text and refer to its equations by their numbers, e.g., Eq.~\mref{eq:bound}; equations of this Supplement are numbered (S1), (S2), etc.

\section{Fisher information of the output field}
\label{sec:tools}

We consider a cavity mode $a$ with the Hamiltonian
\begin{equation}
\label{eq:Ham}
H=\omega a^\dagger a+\frac{\epsilon}{2}\big(a^2+a^{\dagger2}\big),
\end{equation}
written in the frame rotating at a reference frequency; $\omega$ is the detuning of the cavity from this frequency, and $\epsilon$ is the amplitude of the parametric pump. The mode loses photons at the rate $\gamma_l$ into an unobserved channel, whose input field $\bin$ is in the vacuum, and at the rate $\gamma_m$ into a port, whose input and output fields are $\cin$ and $\cout=\sqrt{\gamma_m}\,a-\cin$; the total rate is $\gamma=\gamma_l+\gamma_m$. Before it is measured, the output field passes the imperfect detector, a phase-insensitive Gaussian channel that acts separately on each Fourier component $c[\Omega]$, defined below,
\begin{equation}
\label{eq:detector}
\cdet[\Omega]=\sqrt{\eta(\Omega)}\,\cout[\Omega]+\sqrt{1-\eta(\Omega)}\,\xi[\Omega].
\end{equation}
Here $\eta(\Omega)$ is the detection efficiency, and the noise field $\xi$, independent of $\cout$ and of $\omega$, is in a stationary thermal state with the occupation $\nth(\Omega)/[1-\eta(\Omega)]$, so that a vacuum input is detected as thermal light with the occupation $\nth(\Omega)$. The noise figure of the detector, referred to the output of the cavity, is $q(\Omega)=[1+2\nth(\Omega)]/\eta(\Omega)\ge1$. The fields $\bin$, $\cin$, $\cout$, $\xi$ and $\cdet$ obey $[c(t),c^\dagger(t')]=\delta(t-t')$. In the linear-resonator protocol, $\epsilon=0$ and the input is arbitrary; in the critical protocol, $\epsilon>0$ and $\cin$ is in the vacuum. The resources are the duration $T$ of the protocol and the mean photon number in the cavity, $\bar N=T^{-1}\int_0^T\langle a^\dagger a\rangle\,dt$.

We consider the local estimation of $\omega$~\cite{barndorff2000fisher}: all derivatives with respect to $\omega$ are taken at its true value, with all controls fixed. We use the QFI, which quantifies how much information about $\omega$ can be extracted from the quantum state $\rho_\omega$ in which it is encoded. Formally, a measurement, described by a positive-operator-valued measure $\{E_x\}$, gives the outcome $x$ with the probability $p_\omega(x)=\tr(E_x\rho_\omega)$. Its Fisher information, $F=\sum_x[\dw p_\omega(x)]^2/p_\omega(x)$, bounds the variance of any locally unbiased estimator by the Cram\'er--Rao bound, $\mathrm{Var}\ge1/F$. The Fisher information is additive over independent repetitions, and for many of them the maximum-likelihood estimator attains the bound asymptotically. Maximizing over all measurements gives the QFI~\cite{helstrom1976quantum,braunstein1994statistical},
\begin{equation}
\label{eq:QFI}
\begin{aligned}
&F\le F_Q[\rho_\omega]=\tr\big(\rho_\omega L_\omega^2\big),\\
&\dw\rho_\omega=\tfrac12\big(L_\omega\rho_\omega+\rho_\omega L_\omega\big),
\end{aligned}
\end{equation}
where the second equation defines the symmetric logarithmic derivative $L_\omega$. The bound is attained by a measurement in the eigenbasis of $L_\omega$.

Since we are interested in measurements of the output field after the detector, $\rho_\omega$ in the above formulas is the state of the detected field $\cdet(t)$ over the whole duration of the protocol, together with an ancilla if the input is entangled with one. It is a state of a multimode bosonic system, in which the time $t$, or, after a Fourier transform, the frequency $\Omega$, merely labels the modes. A continuous measurement, such as homodyne detection, is one particular measurement of this state, but \eqref{eq:QFI} also covers measurements that are collective in time, e.g., storing the light in a memory and measuring it at the end. The Fisher information of any detection scheme is therefore bounded by the QFI of this state.
We use the Fourier components $c[\Omega]=(2\pi)^{-1/2}\int e^{i\Omega t}c(t)\,dt$ of the main text and write $c^\dagger[\Omega]\equiv(c[\Omega])^\dagger$. The commutation relations of the fields become $[c[\Omega],c^\dagger[\Omega']]=\delta(\Omega-\Omega')$, so that the Fourier components at different frequencies are independent modes. Explicitly, $\rho_\omega$ is the joint state of the modes $\cdet[\Omega]$, $\Omega\in\mathbb{R}$, and of the ancilla; all other modes, i.e., the light lost through the unobserved channel and in the detector, are traced out. For a record of duration $T$, the frequency modes are dense, with the spacing $2\pi/T$. If the state is stationary with zero mean, as for the critical resonator, any frequency band narrow compared with the features of the spectrum contains many independent pairs of modes at $\pm\Omega$ in nearly the same state, which play the role of the repetitions; the Fisher information then grows linearly with $T$, and the Cram\'er--Rao bound is attained asymptotically. For a coherent drive, the information is carried by the mean field, and homodyne detection attains the QFI for a long record (Sec.~\ref{sec:cohin}).

The bound ${F_Q/T\le4\bar N/\gamma_l}$, Eq.~\mref{eq:bound}, follows from the bounds for quantum metrology under Markovian noise~\cite{demkowicz2017adaptive,wan2022bounds,zhou2018achieving,gorecki2025interplay}. These consider a system with a parameter-dependent Hamiltonian and Markovian noise, allow arbitrary controls and an arbitrarily large noiseless ancilla, and bound the QFI of the joint state of the system and the ancilla at the end of the protocol. In our setting, only the losses at the rate $\gamma_l$ constitute noise. The photons that leave through the readout port are not lost: it couples the cavity to the continuum of modes of the propagating field, which plays the role of the ancilla, and the state of the output field is the state of this ancilla at the end of the protocol. The light sent into the port, together with any further ancilla entangled with it, is the initial state of this ancilla, and the pump in \eqref{eq:Ham}, which does not depend on $\omega$, is a control. Our protocols are thus special cases of the general adaptive strategy considered in these works. An explicit derivation of the bound for the estimation of the frequency of a cavity with losses is given in~\cite{gorecki2026time}. The bound holds for any duration $T$. The other results of this Supplement, like those of the main text, concern the rate $F/T$ in the long-time limit, $T\to\infty$ at fixed $\bar N$, in which transients and boundary effects are negligible.

\section{Linear resonator}
\label{sec:coherent}

\subsection{General formula for the output field}

We first consider the cavity without the pump, $\epsilon=0$, with an arbitrary input state. The cavity is therefore a passive linear system, and the Heisenberg--Langevin equation of the cavity mode and the input--output relation of the port read~\cite{gardiner1985input,walls2007quantum}
\begin{equation}
\label{eq:langevin}
\begin{aligned}
\dot a&=-\Big(i\omega+\frac\gamma2\Big)a+\sqrt{\gamma_m}\,\cin+\sqrt{\gamma_l}\,\bin,\\
\cout&=\sqrt{\gamma_m}\,a-\cin.
\end{aligned}
\end{equation}
In the frequency domain, $\dot a$ becomes $-i\Omega\, a[\Omega]$, and
\begin{equation}
\label{eq:aOmega0}
a[\Omega]=\frac{\sqrt{\gamma_m}\,\cin[\Omega]+\sqrt{\gamma_l}\,\bin[\Omega]}{z_\Omega},\qquad z_\Omega=\frac\gamma2+i(\omega-\Omega).
\end{equation}
Inserting this into $\cout$ and then into \eqref{eq:detector} gives Eq.~\mref{eq:hOmega} of the main text,
\begin{equation}
\label{eq:cdet}
\begin{aligned}
\cdet[\Omega]&=h_\Omega\,\cin[\Omega]+f_\Omega\,\bin[\Omega]+\sqrt{1-\eta(\Omega)}\,\xi[\Omega],\\
h_\Omega&=\sqrt{\eta(\Omega)}\Big(\frac{\gamma_m}{z_\Omega}-1\Big),\qquad
f_\Omega=\frac{\sqrt{\eta(\Omega)\gamma_l\gamma_m}}{z_\Omega},
\end{aligned}
\end{equation}
where ${|h_\Omega|^2+|f_\Omega|^2=\eta(\Omega)}$. It is convenient to introduce
\begin{equation}
\label{eq:x}
x_\Omega=\gamma_l w_\Omega=\frac{\gamma_l\gamma_m}{|z_\Omega|^2}\le1,
\end{equation}
with ${w_\Omega=\gamma_m/|z_\Omega|^2}$ of Eq.~\mref{eq:resource}. It is the probability, $|f_\Omega|^2/\eta(\Omega)$, that a photon entering the cavity at the frequency $\Omega$ is absorbed inside it, and it equals one only on resonance, $\Omega=\omega$, with an impedance-matched port, $\gamma_m=\gamma_l$. Using ${\dw h_\Omega=-i\sqrt{\eta(\Omega)}\,\gamma_m/z_\Omega^2}$, we find
\begin{equation}
\label{eq:hprops}
|h_\Omega|^2=\eta(\Omega)\,(1-x_\Omega),\qquad |\dw h_\Omega|^2=\eta(\Omega)\,w_\Omega^2.
\end{equation}

The resource can also be expressed through the input. Since $\bin$ is in the vacuum, it does not contribute to normally ordered expectation values, and Plancherel's theorem and \eqref{eq:aOmega0} give
\begin{equation}
\label{eq:res}
\begin{aligned}
\bar NT&=\int_0^T\langle a^\dagger(t)\,a(t)\rangle\,dt\\
&\simeq\int_{-\infty}^{\infty}\langle a^\dagger(t)\,a(t)\rangle\,dt\\
&=\int\langle a^\dagger[\Omega]\,a[\Omega]\rangle\,d\Omega\\
&=\int w_\Omega\,\nu(\Omega)\,d\Omega,
\end{aligned}
\end{equation}
with the photon spectrum of the input, ${\nu(\Omega)=\langle\cin^\dagger[\Omega]\cin[\Omega]\rangle}$; this is Eq.~\mref{eq:resource} of the main text and is valid for $\langle a^\dag (T)a (T)\rangle/\gamma\ll \bar N T$. The approximation in the second line extends the integral to all times, i.e., counts the ring-down of the cavity after the input is switched off, which lasts a time of order $1/\gamma$. For an input spread over a duration long compared with $1/\gamma$, this changes $\bar NT$ by a relative amount of order $1/(\gamma T)$, which does not affect the rates in the long-time limit.

\subsection{Coherent input}
\label{sec:cohin}

For a coherent input with the amplitude $\alpha(t)$, each mode $\cdet[\Omega]$ in \eqref{eq:cdet} is in a displaced thermal state, with the mean amplitude $h_\Omega\alpha[\Omega]$ and the quadrature variance $1+2\nth(\Omega)$ in units of the vacuum; different modes are independent, and only the means depend on $\omega$. For a family of Gaussian states of modes $c_i$ whose covariance matrix does not depend on the parameter, the QFI is determined by the displacement alone~\cite{monras2013phase,safranek2019estimation}:
\begin{equation}
\label{eq:FQgauss}
F_Q=2\dw\mathbf d^{T}\,\sigma^{-1}\,\dw\mathbf d,
\end{equation}
where $\mathbf d$ is the vector of the mean values of the quadratures $(c_i+c_i^\dagger)/\sqrt{2}$ and $-i(c_i-c_i^\dagger)/\sqrt{2}$, and $\sigma$ is the symmetrized covariance matrix of these quadratures, normalized such that it is the identity for the vacuum. For our state, $\sigma$ is diagonal, with the entries $1+2\nth(\Omega)$ for both quadratures of $\cdet[\Omega]$, and summing over the modes gives
\begin{equation}
\label{eq:FQcoh}
F_Q=4\int\frac{|\dw h_\Omega|^2}{1+2\nth(\Omega)}\,\nu(\Omega)\,d\Omega,
\end{equation}
where $\nu(\Omega)=|\alpha[\Omega]|^2$ is the photon spectrum of the coherent input. With \eqref{eq:hprops}, \eqref{eq:res} and the normalized spectrum of the intracavity photons, $p(\Omega)=w_\Omega\nu(\Omega)/(\bar NT)$, this becomes Eq.~\mref{eq:coh} of the main text,
\begin{equation}
\label{eq:cohS}
\frac{F_Q}{T}=\int x_\Omega\,\frac{p(\Omega)}{q(\Omega)}\,d\Omega\cdot\frac{4\bar N}{\gamma_l}.
\end{equation}

\emph{Optimal coherent drive---} The rate \eqref{eq:cohS} is an average of $x_\Omega/q(\Omega)$ over the spectrum $p(\Omega)$, so the best coherent drive is monochromatic, at the frequency where this ratio is largest. For a given drive frequency, the port coupling enters only through $x_\Omega$. With $\delta=\Omega-\omega$, $x_\Omega=\gamma_l\gamma_m/[(\gamma_l+\gamma_m)^2/4+\delta^2]$ is largest at $\gamma_m^2=\gamma_l^2+4\delta^2$, where $(\gamma_l+\gamma_m)^2/4+\delta^2=\gamma_m(\gamma_l+\gamma_m)/2$, and hence
\begin{equation}
\label{eq:xmax}
x_\Omega^{\max}=\frac{2\gamma_l}{\gamma_l+\gamma_m}=\frac{2}{1+\sqrt{1+4(\Omega-\omega)^2/\gamma_l^2}}.
\end{equation}
On resonance, $x_\omega^{\max}=1$ at $\gamma_m=\gamma_l$, where the reflected drive and the light leaking out of the cavity cancel, $h_\omega=0$. A resonant drive with an impedance-matched port thus gives $F_Q/T=q(\omega)^{-1}\cdot4\bar N/\gamma_l$. If the detector is less noisy away from the resonance, a drive at another frequency, with the port coupling adjusted to it, can do better. The optimal coherent drive minimizes $q(\Omega)/x^{\max}_\Omega$ and gives
\begin{equation}
\label{eq:cohopt}
\frac{F_Q}{T}=\max_\Omega\frac{x^{\max}_\Omega}{q(\Omega)}\cdot\frac{4\bar N}{\gamma_l}.
\end{equation}
In units of $4\bar N/\gamma_l$, this rate lies between $q(\omega)^{-1}$ and $q_{\min}^{-1}$, where $q_{\min}=\min_\Omega q(\Omega)$.

\emph{Homodyne detection---} Homodyne detection attains \eqref{eq:cohopt}. Consider a monochromatic drive at the frequency $\Omega_{\rm d}$, with the local oscillator at the same frequency. In the frame rotating at $\Omega_{\rm d}$, the input amplitude $\alpha$ is constant, and so is the mean of the homodyne current $I_\theta=e^{-i\theta}\cdet+e^{i\theta}\cdet^\dagger$, $2\,\mathrm{Re}(e^{-i\theta}h_{\Omega_{\rm d}}\alpha)$. The noise of the current does not depend on $\omega$, and its spectral density at zero frequency in this frame, which comes from the detected modes at $\Omega_{\rm d}$, is $1+2\nth(\Omega_{\rm d})$: the vacuum fluctuations of the input, of $\bin$ and of $\xi$ contribute together $1$, and the thermal part of $\xi$ adds $2\nth(\Omega_{\rm d})$. Since $\omega$ is encoded only in the constant mean, and not in the time dependence of the current, all information is in its time average, whose variance over a long record of duration $T$ is $[1+2\nth(\Omega_{\rm d})]/T$. The mean changes with $\omega$ as $2\,\mathrm{Re}(e^{-i\theta}\dw h_{\Omega_{\rm d}}\alpha)$, so the record carries the Fisher information $4T\,[\mathrm{Re}(e^{-i\theta}\dw h_{\Omega_{\rm d}}\alpha)]^2/[1+2\nth(\Omega_{\rm d})]$. For the local oscillator in phase with $\dw h_{\Omega_{\rm d}}\alpha$, this equals $4T\,|\dw h_{\Omega_{\rm d}}|^2|\alpha|^2/[1+2\nth(\Omega_{\rm d})]$, the QFI \eqref{eq:FQcoh} for this drive.

The coherently driven cavity was also discussed in Ref.~\cite{gorecki2025interplay}, where it was shown that, for an ideal detector, counting the photons of the output field also attains the bound \mref{eq:bound}. That protocol, however, relies on operating at the dark port, where the reflected drive cancels the mean field leaked from the cavity, and is therefore very sensitive to false-positive counts, such as those caused by thermal light. Homodyne detection, in contrast, loses only the factor $q(\omega)^{-1}$ for a resonant drive. Finally, a coherent drive is often described by the linear Hamiltonian $H_{\rm d}=i\sqrt{\gamma_m}\,[\alpha(t)a^\dagger-\alpha^*(t)a]$ with the vacuum at the input~\cite{mollow1975pure,walls2007quantum,combes2017slh}. It generates the same term $\sqrt{\gamma_m}\,\alpha(t)$ in \eqref{eq:langevin}, and the output differs only by the missing reflected drive $-\alpha(t)$, a known displacement that changes neither the QFI nor the Fisher information of homodyne detection.

\subsection{Bound for an arbitrary input}
\label{sec:bound}

We now derive the bound \mref{eq:etabound},
\begin{equation}
\label{eq:etaboundS}
\begin{aligned}
\frac{F_Q}{T}&\le\frac{2(1+\bar N)}{1+(1+2\bar N)\,q^\star}\cdot\frac{4\bar N}{\gamma_l},\\
q^\star&=\min_\Omega\bigg[1+\frac{q(\Omega)-1}{x^{\max}_\Omega}\bigg],
\end{aligned}
\end{equation}
with $x^{\max}_\Omega$ from \eqref{eq:xmax}, in the long-time limit, $T\to\infty$ at fixed $\bar N$. It holds for any input state of the port: squeezed, correlated across frequencies, and entangled with an ancilla. A mixed input can always be purified by enlarging the ancilla, so we take, without loss of generality, the joint state $|\psi\rangle$ of the input and the ancilla to be pure. The input is prepared before the protocol; a feedback of the measurement record into the input is not considered.

\emph{A single frequency mode---} For a record of duration $T$, we use the discrete frequency modes with the spacing $2\pi/T$ of Sec.~\ref{sec:tools}, labeled by $j$, and treat each of them as a single mode on which the cavity and the detector act as in \eqref{eq:cdet}. For a finite $T$, this holds only approximately: $h_\Omega$, $\eta(\Omega)$ and $\nth(\Omega)$ vary across the spacing $2\pi/T$, and the light that leaves the cavity after the end of the input is included as in \eqref{eq:res}. These effects vanish in the rate $F_Q/T$ as $T\to\infty$ at fixed $\bar N$, as we show at the end of this subsection with a treatment that does not use the discrete modes. We first present the argument with the discrete modes, where it is most transparent.

Consider one such mode, at the frequency $\Omega$; we suppress the index $j$, denote the input and the detected mode by $c$ and $d$, and write $h=h_\Omega$, $\eta=\eta(\Omega)$, $n=\nth(\Omega)$, $x=x_\Omega$, and a prime for $\dw$. By \eqref{eq:cdet}, the mode passes a phase-insensitive Gaussian channel with the amplitude transmission $h$ and the added noise $n$: a vacuum input is detected as thermal light with the occupation $n$. The same channel is obtained from
\begin{equation}
\label{eq:twomodes}
d=h\,c+L\,e_1+\sqrt{n}\,e_2^\dagger,\qquad L=\sqrt{1+n-|h|^2},
\end{equation}
where $e_1$ and $e_2$ are independent modes in the vacuum. Indeed, \eqref{eq:twomodes} gives the mean field $h\langle c\rangle$, $[d,d^\dagger]=1$ and, for a vacuum input, $\langle d^\dagger d\rangle=n$. It describes a pure loss with the amplitude transmission $h/\sqrt{1+n}$, whose environment is $e_1$, followed by a quantum-limited phase-insensitive amplifier of gain $1+n$, whose idler is $e_2$~\cite{garcia2012majorization,gagatsos2017bounding}. The loss combines the absorption inside the cavity with the pure loss of transmissivity $\eta/(1+n)$ in the detector, and the amplifier accounts for the noise added by the detector. The state of the detected light depends only on the channel, not on how it is implemented, so we may compute the QFI as if the light passed through \eqref{eq:twomodes}.

\emph{Purification---} Let $U_\omega$ be the unitary that implements \eqref{eq:twomodes} on the modes $c$, $e_1$ and $e_2$. The state $|\Psi_\omega\rangle=U_\omega|\Psi_0\rangle$, with $|\Psi_0\rangle=|\psi\rangle|0\rangle_{e_1}|0\rangle_{e_2}$, describes the detected light, the two remaining output modes, which are not observed, and the ancilla; it is a purification of the joint state $\rho_\omega$ of the detected light and the ancilla. The QFI of a mixed state is the minimum of the QFI of its purifications, $4(\langle\dw\Psi|\dw\Psi\rangle-|\langle\Psi|\dw\Psi\rangle|^2)$, over all of them~\cite{fujiwara2008fibre,escher2011general}. Any purification thus gives an upper bound, and we may follow $U_\omega$ by any unitary that acts on the unobserved modes alone and depends on $\omega$; this is the gauge freedom of the purification. With the anti-Hermitian generator $G=U_\omega^\dagger\dw U_\omega$, the derivative of the purification is $\dw|\Psi_\omega\rangle=U_\omega G\,|\Psi_0\rangle$, and
\begin{equation}
\label{eq:purif}
F_Q[\rho_\omega]\le4\big(\|G|\Psi_0\rangle\|^2-|\langle\Psi_0|G|\Psi_0\rangle|^2\big).
\end{equation}
In the Heisenberg picture, the detected mode is the operator $U_\omega^\dagger d\,U_\omega$ of the input modes given by \eqref{eq:twomodes}, and its derivative is $[d,G]$. Since $n$ does not depend on $\omega$, the generator must therefore satisfy
\begin{equation}
\label{eq:Gcond}
[d,G]=h'c+L'e_1,\qquad L'=-\frac{\mathrm{Re}(h^*h')}{L}.
\end{equation}
Two generators that satisfy \eqref{eq:Gcond} differ by an operator that commutes with $d$ and $d^\dagger$, i.e., one that acts only on the unobserved modes, in accordance with the gauge freedom.

\emph{Distributing the change between the two environments---} We take the generator
\begin{multline}
\label{eq:G}
G=\big(\chi_1\,e_1^\dagger c+\chi_2\,c^\dagger e_2^\dagger+\chi_3\,e_1^\dagger e_2^\dagger-{\rm H.c.}\big)\\
+i\phi\,e_1^\dagger e_1+i\psi\,e_2^\dagger e_2,
\end{multline}
with complex $\chi_k$ and real $\phi$, $\psi$. Its first term transfers photons from the input into the environment of the loss, the second creates correlated pairs of photons in the signal and in the idler of the amplifier, and the third creates pairs in the two unobserved modes. The last two terms rotate the phases of the unobserved modes; since they annihilate the vacuum, they cost nothing. Using $[e_2^\dagger,G]=\chi_2^*c+\chi_3^*e_1-i\psi e_2^\dagger$, we find
\begin{multline}
\label{eq:dG}
[d,G]=\big(L\chi_1+\sqrt n\,\chi_2^*\big)c+\big(-h\chi_1^*+i\phi L+\sqrt n\,\chi_3^*\big)e_1\\
+\big(h\chi_2+L\chi_3-i\sqrt n\,\psi\big)e_2^\dagger .
\end{multline}
The coefficient of $c$ must equal $h'$, which can be split between the transfer into the environment of the loss, $\chi_1$, and the pair creation, $\chi_2$. With $0\le s\le1$ and $E=L^2+n=1+2n-|h|^2$, we choose
\begin{equation}
\label{eq:coefs}
\begin{aligned}
\chi_1&=\Big(1-\frac{sn}{E}\Big)\frac{h'}{L},&
\chi_2&=\frac{s\sqrt n}{E}\,(h')^*,\\
\chi_3&=-\frac{s\sqrt n}{E}\,\frac{\mathrm{Re}[h(h')^*]}{L},&
\psi&=\frac{s}{E}\,\mathrm{Im}[h(h')^*],
\end{aligned}
\end{equation}
and $\phi=\mathrm{Im}(h\chi_1^*-\sqrt n\,\chi_3^*)/L$. The coefficients in \eqref{eq:dG} then reduce to $h'$, $L'$ and zero, as required by \eqref{eq:Gcond}: the rotation of the idler cancels the imaginary part of $h\chi_2$, the pair creation in the unobserved modes cancels its real part, and the rotation of $e_1$ adjusts the coefficient of $e_1$. The parameter $s$ sets the share of the change assigned to the idler. For $s=0$, the generator only transfers photons into the environment of the loss, as in the purification used for pure loss~\cite{escher2011general,demkowicz2012elusive}; the bound obtained in this way is the QFI bound for the light before the amplifier, which ignores the noise added by the amplifier.

\emph{Single-mode bound---} Acting on $|\Psi_0\rangle$, only the three terms of \eqref{eq:G} that create excitations in the unobserved modes survive. They excite orthogonal states of these modes, with one photon in $e_1$, one photon in $e_2$, or one photon in each. Hence $\langle\Psi_0|G|\Psi_0\rangle=0$ and, with the mean photon number $m=\langle c^\dagger c\rangle$ of the input,
\begin{equation}
\label{eq:Gnorm}
\begin{aligned}
\|G|\Psi_0\rangle\|^2&=m|\chi_1|^2+(m+1)|\chi_2|^2+|\chi_3|^2\\
&=|h'|^2\bigg[\frac{m}{L^2}\Big(1-\frac{sn}{E}\Big)^2+\frac{s^2n}{E^2}\,(m+B)\bigg],
\end{aligned}
\end{equation}
where
\begin{equation}
\label{eq:B}
B=1+\frac{[\mathrm{Re}(h^*h')]^2}{L^2|h'|^2}=1+\frac{\eta\gamma_l^2(\Omega-\omega)^2}{L^2|z_\Omega|^4}\ge1.
\end{equation}
The pair creation acts also when the input is empty, which gives the vacuum contributions $|\chi_2|^2$ and $|\chi_3|^2$, collected in $B$. We express the result through
\begin{equation}
\label{eq:Q12}
Q_1=1+\frac{1}{x}\Big(\frac{1+n}{\eta}-1\Big),\qquad Q_2=1+\frac{q(\Omega)-1}{x},
\end{equation}
for which, by \eqref{eq:hprops}, $1/Q_1=\eta x/L^2$ and $1/Q_2=\eta x/E$; note that $1\le Q_1\le Q_2$. With $|h'|^2=\eta w_\Omega^2$, a short calculation turns \eqref{eq:Gnorm} into
\begin{multline}
\label{eq:Cs}
\frac{\gamma_l}{w_\Omega}\,\|G|\Psi_0\rangle\|^2=\frac{m}{Q_2}\\
+\Big(\frac1{Q_1}-\frac1{Q_2}\Big)\Big[m(1-s)^2+\frac{BQ_1}{Q_2}\,s^2\Big].
\end{multline}
For $s=0$, it reduces to $m/Q_1$. The minimum over $s$ is reached at $s=m/(m+BQ_1/Q_2)$ and equals
\begin{equation}
\label{eq:Phi}
\min_s\frac{\gamma_l}{w_\Omega}\,\|G|\Psi_0\rangle\|^2=B\,\Phi_\Omega\Big(\frac mB\Big),\quad \Phi_\Omega(y)=\frac{y(1+y)}{Q_1+Q_2\,y}.
\end{equation}
The bound per photon, $\Phi_\Omega(y)/y$, decreases from $1/Q_1$ for a weak input to $1/Q_2$ for a strong one. For a weak input, it is best to assign the change to the environment of the loss, since the pair creation would mainly add vacuum contributions. For a strong input, these contributions are negligible, and assigning part of the change to the idler accounts for the noise added by the amplifier.
A related purification argument was recently employed to bound the energy-constrained QFI for single-mode thermal-loss channels with parameter-independent phase~\cite{Gardner2026a}.

\emph{From one mode to the QFI rate---} The generators of different frequency modes create excitations in different unobserved modes. These excitations are orthogonal whatever the correlations of the input between frequencies, so the contributions of the modes to \eqref{eq:purif} add, and correlations of the input do not help. Let $m_j$ be the mean photon number of the input in the mode $j$, at the frequency $\Omega_j$. By \eqref{eq:res}, $\bar NT=\sum_j w_{\Omega_j}m_j$, and \eqref{eq:purif} with \eqref{eq:Phi} gives, in units of the bound \mref{eq:bound},
\begin{equation}
\label{eq:RT}
\begin{aligned}
\mathcal R_T&\equiv\frac{\gamma_lF_Q}{4\bar NT}\le\frac1{\bar N}\sum_jW_j\,\Phi_{\Omega_j}(y_j),\\
W_j&=\frac{w_{\Omega_j}B_{\Omega_j}}{T},\qquad y_j=\frac{m_j}{B_{\Omega_j}},\qquad \sum_jW_jy_j=\bar N.
\end{aligned}
\end{equation}

\emph{Maximizing over the input spectrum---} Let $Q_k^\star=\min_\Omega Q_k(\Omega)$ and $\Phi^\star(y)=y(1+y)/(Q_1^\star+Q_2^\star y)$. Since $\Phi_\Omega$ decreases with $Q_1$ and $Q_2$, $\Phi_\Omega\le\Phi^\star$. Moreover, $\Phi^\star$ is concave, $\Phi^{\star\prime\prime}(y)=2Q_1^\star(Q_1^\star-Q_2^\star)/(Q_1^\star+Q_2^\star y)^3\le0$, because $Q_1^\star\le Q_2^\star$. Jensen's inequality with the normalized weights $W_j/W$, where $W=\sum_jW_j$, gives
\begin{equation}
\label{eq:jensen}
\mathcal R_T\le\frac W{\bar N}\,\Phi^\star\Big(\frac{\bar N}W\Big)=\frac{W+\bar N}{WQ_1^\star+\bar NQ_2^\star}.
\end{equation}
This expression increases with $W$, and $W\le1$. Indeed, for $T\to\infty$, $W=\int w_\Omega B_\Omega\,d\Omega/2\pi$, since $d\Omega$ contains $T\,d\Omega/2\pi$ modes. Since $L^2=1+n-\eta+\eta x\ge\eta x$, Eq.~\eqref{eq:B} gives $B_\Omega\le1+\gamma_l(\Omega-\omega)^2/(\gamma_m|z_\Omega|^2)$, and with $\int w_\Omega\,d\Omega/2\pi=\gamma_m/\gamma$ and $\int w_\Omega(\Omega-\omega)^2|z_\Omega|^{-2}\,d\Omega/2\pi=\gamma_m/(2\gamma)$ we obtain $W\le(\gamma_m+\gamma_l/2)/\gamma\le1$. Therefore, for $\mathcal R=\limsup_{T\to\infty}\mathcal R_T$,
\begin{equation}
\label{eq:boundQ}
\mathcal R\le\frac{1+\bar N}{Q_1^\star+\bar NQ_2^\star}\le\frac{2(1+\bar N)}{1+(1+2\bar N)\,Q_2^\star},
\end{equation}
where the last step uses $2Q_1-Q_2=1+(1/\eta-1)/x\ge1$.

\emph{Port coupling and the effective noise figure---} The bound \eqref{eq:boundQ} holds for a given port coupling. Both $Q_1$ and $Q_2$ decrease as $x_\Omega$ increases, so replacing $x_\Omega$ by its maximum over $\gamma_m$, Eq.~\eqref{eq:xmax}, gives a bound that holds for every $\gamma_m$. With this replacement, $Q_2^\star$ becomes $q^\star$ of \eqref{eq:etaboundS}, and \eqref{eq:boundQ} becomes \eqref{eq:etaboundS}. Since $x^{\max}_\Omega\le1$ and $q\ge1$, each term in the minimum that defines $q^\star$ is at least $q(\Omega)$, so $q^\star\ge q_{\min}$; on resonance, $x^{\max}_\omega=1$, so $q^\star\le q(\omega)$. For a frequency-independent detector, both minima are reached on resonance, $Q_1^\star=(1+\nth)/\eta$ and $Q_2^\star=q$, and the first bound in \eqref{eq:boundQ} reads
\begin{equation}
\label{eq:boundconst}
\frac{F_Q}{T}\le\frac{\eta(1+\bar N)}{1+\nth+(1+2\nth)\bar N}\cdot\frac{4\bar N}{\gamma_l}.
\end{equation}
For pure detection loss, $\nth=0$, $Q_1=Q_2$, and \eqref{eq:boundQ} gives $\mathcal R\le1/Q_2^\star$ at every $\bar N$.

\emph{Finite duration: setting---} We now derive the bound without the discrete modes, for an input pulse of finite duration. The input, together with the ancilla, is in an arbitrary pure state in which the excitations of the port field are confined to the time interval $[0,T]$, and the cavity is empty at $t=0$. We consider the complete output, including the decay of the cavity field after $T$, and count the photons in the cavity during this decay in the resource, $\bar NT=\int_0^\infty\langle a^\dagger a\rangle\,dt$, as in the second line of \eqref{eq:res}. Discarding the output after $T$ can only decrease the QFI. The photons left in the cavity at $T$ change $\bar N$ by an amount that vanishes for $T\to\infty$, unless their number grows proportionally to $T$. We take $\nth$ bounded; an unbounded $\nth$ can be capped, since the actual detector then equals the capped one followed by additional Gaussian noise, which cannot increase the QFI. We first assume $q_{\min}>1$, which implies that $L^2=1+n-|h|^2\ge1+n-\eta$ is bounded away from zero.

\emph{Operator form of the generator---} We work on the one-particle space of wave packets of the port field. Functions of frequency, such as $h_\Omega$ or $w_\Omega$, act on it by multiplication in the frequency domain, and $P$ denotes the projector onto the wave packets supported in $[0,T]$. In an orthonormal basis of wave packets, we collect the annihilation operators of the input, of $e_1$ and of $e_2$ into the columns $c$, $e_1$ and $e_2$, and denote by $e_2^\sharp$ the column of the creation operators of $e_2$. Since $e_1$ and $e_2$ are auxiliary, we may choose their bases such that \eqref{eq:twomodes} holds for all frequencies at once,
\begin{equation}
\label{eq:chop}
d=h\,c+L\,e_1+S\,e_2^\sharp,\qquad S=\sqrt{\nth},
\end{equation}
where $h$, $L$ and $S$ act as matrices on the columns. The input enters only through its one-particle density matrix $\Gamma$, with the entries $\Gamma_{jk}=\langle c_k^\dagger c_j\rangle$. Since the input is confined to $[0,T]$, $\Gamma=P\Gamma P$. For a function $g$ of frequency, $\tr(\Gamma g)=\int g(\Omega)\,\nu(\Omega)\,d\Omega$; in particular, $\bar NT=\tr(\Gamma w)$. The generator \eqref{eq:G} becomes
\begin{multline}
\label{eq:Gop}
G=\big(e_1^\dagger A\,c+c^\dagger V e_2^\sharp+e_1^\dagger Z e_2^\sharp-{\rm H.c.}\big)\\
+e_1^\dagger X e_1+e_2^\dagger Y^{\rm T}e_2,
\end{multline}
with operators $A$, $V$, $Z$, $X$ and $Y$ on the one-particle space, where $X$ and $Y$ are anti-Hermitian. As in \eqref{eq:dG}, the condition $[d,G]=h'c+L'e_1$ determines three of them once $V$ and $Y$ are chosen,
\begin{equation}
\label{eq:AZX}
\begin{aligned}
A&=L^{-1}(h'-SV^\dagger),\qquad Z=L^{-1}(SY-hV),\\
X&=L^{-1}(L'+hA^\dagger-SZ^\dagger).
\end{aligned}
\end{equation}
The operator $X$ is anti-Hermitian, as required, since $LXL+(LXL)^\dagger=(L^2+|h|^2)'=0$. The terms of \eqref{eq:Gop} that create excitations in the unobserved modes again give orthogonal contributions, and \eqref{eq:purif} becomes
\begin{equation}
\label{eq:exactT}
\frac{F_Q}4\le\tr\big[\Gamma(A^\dagger A+VV^\dagger)\big]+\|V\|^2_{\rm HS}+\|Z\|^2_{\rm HS},
\end{equation}
where $\|V\|^2_{\rm HS}=\tr(V^\dagger V)$ is the Hilbert--Schmidt norm. This inequality holds for every $T$. Its first term comes from the photons of the input, and the last two are the vacuum contributions of the pair creation. They are finite only if $V$ and $Z$ are Hilbert--Schmidt operators, which is why the pair creation must be restricted to the time window of the input.

\emph{Choice of the generator---} We choose
\begin{equation}
\label{eq:VY}
V^\dagger=\ell P,\qquad Y=\frac i2\,(\psi P+P\psi),
\end{equation}
where $\ell=\chi_2^*=s\sqrt n\,h'/E$ and $\psi$ are the functions of frequency of \eqref{eq:coefs}, with a split $s(\Omega)\in[0,1]$ that does not depend on $T$. For $q_{\min}>1$, the functions $\ell$, $\psi$, $L^{-1}h$ and $L^{-1}S$ are bounded, and $\ell$ and $\psi$ are square integrable, since $|h'|=\sqrt\eta\,w_\Omega$. On the input, $P$ acts as the identity, so $A$ acts as the multiplication by $\chi_1=L^{-1}(h'-S\ell)$, and, exactly,
\begin{equation}
\label{eq:signalT}
\tr(\Gamma A^\dagger A)=\tr(\Gamma|\chi_1|^2),\qquad \tr(\Gamma VV^\dagger)=\tr(\Gamma|\chi_2|^2).
\end{equation}
For the vacuum contributions, we need two norms. For a square-integrable function $g$ of frequency, integrating the kernels in the time domain gives
\begin{equation}
\label{eq:HS}
\begin{aligned}
\|gP\|^2_{\rm HS}&=T\int|g|^2\,\frac{d\Omega}{2\pi},\\
\|[P,g]\|^2_{\rm HS}&=2\int\min(T,|\tau|)\,|k_g(\tau)|^2\,d\tau,
\end{aligned}
\end{equation}
where $k_g(\tau)=\int g\,e^{-i\Omega\tau}\,d\Omega/2\pi$ is the kernel of $g$ in the time domain. The second norm grows more slowly than $T$, since $\min(T,|\tau|)/T\to0$ for every $\tau$. The first relation gives $\|V\|^2_{\rm HS}=T\int|\chi_2|^2\,d\Omega/2\pi$ exactly. In $Z$, we write $P\psi=\psi P+[P,\psi]$ and $P\ell^*=\ell^*P+[P,\ell^*]$, which gives $Z=\chi_3P$ up to commutators, with $\chi_3=L^{-1}(iS\psi-h\chi_2)$ of \eqref{eq:coefs}. By \eqref{eq:HS}, the commutators change $\|Z\|^2_{\rm HS}$ by an amount that grows more slowly than $T$. With $|\chi_2|^2+|\chi_3|^2=B|\chi_2|^2$, Eq.~\eqref{eq:exactT} becomes
\begin{equation}
\label{eq:FT}
\frac{F_Q}4\le\tr\big[\Gamma(|\chi_1|^2+|\chi_2|^2)\big]+T\int B|\chi_2|^2\,\frac{d\Omega}{2\pi}+o(T),
\end{equation}
where the correction $o(T)$, divided by $T$, vanishes for $T\to\infty$, and it does not depend on the input. This is \eqref{eq:Gnorm} summed over the frequencies, with the number of modes per unit frequency, $T/2\pi$, now derived rather than assumed.

\emph{Bound on the rate---} In \eqref{eq:Cs}, the coefficient of $m$ is $(\gamma_l/w_\Omega)(|\chi_1|^2+|\chi_2|^2)$, and the remaining term is $(\gamma_l/w_\Omega)B|\chi_2|^2$. With the normalized spectrum of the intracavity photons, $p(\Omega)=w_\Omega\nu(\Omega)/(\bar NT)$, Eq.~\eqref{eq:FT} therefore gives
\begin{multline}
\label{eq:A1}
\mathcal R_T\le\Big\langle\frac1{Q_2}+\Big(\frac1{Q_1}-\frac1{Q_2}\Big)(1-s)^2\Big\rangle_{p}\\
+\frac1{\bar N}\int w_\Omega B\,\Big(\frac1{Q_1}-\frac1{Q_2}\Big)\frac{Q_1}{Q_2}\,s^2\,\frac{d\Omega}{2\pi}+o(1),
\end{multline}
where $\langle g\rangle_p=\int g\,p\,d\Omega$. No assumption on the input is needed; in particular, its spectrum may depend on $T$. In the discrete-mode derivation, the split was chosen for each mode according to its occupation. Here $s(\Omega)$ must not depend on $T$, and we choose it through a single parameter $v_0\ge1/Q_2^\star$,
\begin{equation}
\label{eq:sv0}
s=\bigg[1-\Big(\frac{v_0-1/Q_2}{1/Q_1-1/Q_2}\Big)^{1/2}\bigg]_+,
\end{equation}
with $[a]_+=\max(a,0)$, and $s=0$ where $Q_1=Q_2$. The coefficient under the average in \eqref{eq:A1} is then at most $v_0$, and the integrand of the second term becomes $w_\Omega B\,b_{v_0}(\Omega)$, with
\begin{equation}
\label{eq:bv0}
\begin{aligned}
b_{v_0}&=\frac{Q_1}{Q_2}\Big[\Big(\frac1{Q_1}-\frac1{Q_2}\Big)^{1/2}-\Big(v_0-\frac1{Q_2}\Big)^{1/2}\Big]_+^2\\
&=\sup_{y\ge0}\big[\Phi_\Omega(y)-v_0y\big].
\end{aligned}
\end{equation}
Taking $T\to\infty$ and using $\Phi_\Omega\le\Phi^\star$, we obtain, for every $v_0\ge1/Q_2^\star$,
\begin{equation}
\label{eq:dual}
\begin{aligned}
\mathcal R&\le v_0+\frac1{\bar N}\int w_\Omega B\,b_{v_0}\,\frac{d\Omega}{2\pi}\\
&\le v_0+\frac W{\bar N}\,\sup_{y\ge0}\big[\Phi^\star(y)-v_0y\big],
\end{aligned}
\end{equation}
with $W=\int w_\Omega B_\Omega\,d\Omega/2\pi$. The infimum of the right-hand side over $v_0$ is $(W/\bar N)\,\Phi^\star(\bar N/W)$, since the concave function $\Phi^\star$ is the infimum of its tangents, whose slopes are all at least $1/Q_2^\star$. This is the right-hand side of \eqref{eq:jensen}, from which \eqref{eq:boundQ} and \eqref{eq:etaboundS} follow as before.

\emph{Detectors with $q_{\min}=1$---} If $q(\Omega)=1$ on a set of frequencies of nonzero measure, then $q^\star=1$, and \eqref{eq:etaboundS} coincides with \mref{eq:bound}. If, instead, the detector approaches ideal detection only at large detunings, $L^{-1}$ is unbounded, and $\ell$ and $\psi$ must in addition be truncated at large detunings; \eqref{eq:A1} then follows after a sequence of limits, which we do not reproduce here. The argument above is complete for $q_{\min}>1$, i.e., when the noise figure is bounded away from one. For a discontinuous detector spectrum, the minima in $Q_k^\star$ and $q^\star$ are understood as essential infima.

\subsection{Displaced squeezed input}
\label{sec:squeezed}

A displaced squeezed input attains $(q^\star)^{-1}\cdot4\bar N/\gamma_l$ in the long-time limit, at every $\bar N$. Consider an input in a single temporal mode centered at the frequency $\Omega$, e.g., a pulse of duration $T$, whose bandwidth vanishes as $T\to\infty$. Denote its coherent amplitude by $\alpha_{\rm in}$ and its squeezing parameter by $r_{\rm sq}$. Its mean photon number, $m=|\alpha_{\rm in}|^2+\sinh^2r_{\rm sq}$, is fixed by the resource, $m=\bar NT/w_\Omega$, by \eqref{eq:res} in the narrowband limit. After the cavity and the detector, the mode is in a Gaussian state with the mean $h_\Omega\alpha_{\rm in}$. We choose the squeezing angle such that the squeezed quadrature, after the cavity, is parallel to the derivative of the mean, $(\dw h_\Omega)\alpha_{\rm in}$. In units of the vacuum, the variance of the detected light in this quadrature is
\begin{equation}
\label{eq:sigma2}
\sigma^2=1+2\nth(\Omega)-|h_\Omega|^2+|h_\Omega|^2e^{-2r_{\rm sq}}.
\end{equation}
The first part does not depend on the input: it consists of the vacuum noise that enters through the unobserved channel and the detector, and of the thermal noise of the detector. The last term is the noise of the input reflected by the cavity, which squeezing reduces. Homodyne detection of this quadrature gives a Gaussian outcome whose mean changes with $\omega$ at the rate $2|(\dw h_\Omega)\alpha_{\rm in}|$, so that its Fisher information, and hence the QFI, is at least $4|\dw h_\Omega|^2|\alpha_{\rm in}|^2/\sigma^2$. Let the number of squeezed photons grow while their fraction vanishes, e.g., $\sinh^2r_{\rm sq}=\sqrt m$. Since $m=\bar NT/w_\Omega\to\infty$ as $T\to\infty$ at fixed $\bar N$, $e^{-2r_{\rm sq}}\to0$ and $|\alpha_{\rm in}|^2/m\to1$. With \eqref{eq:hprops}, we obtain
\begin{equation}
\label{eq:Rsq}
\begin{aligned}
\frac{\gamma_lF_Q}{4\bar NT}&\ge\frac{\gamma_l|\dw h_\Omega|^2|\alpha_{\rm in}|^2}{w_\Omega\, m\,\sigma^2}\\
&\to\frac{\eta x_\Omega}{1+2\nth-\eta(1-x_\Omega)}=\frac1{Q_2(\Omega)}.
\end{aligned}
\end{equation}
Choosing the frequency and the port coupling that minimize $Q_2$ gives $(q^\star)^{-1}$. Together with \eqref{eq:etaboundS}, $1/q^\star\le\mathcal R\le2(1+\bar N)/[1+(1+2\bar N)q^\star]$, and the relative difference between the two values, $(q^\star-1)/[1+(1+2\bar N)q^\star]$, is smaller than $1/(1+2\bar N)$.

\emph{Narrowband limit---} Formally, one may detect only the temporal mode of the input pulse. This gives a single-mode Gaussian channel whose amplitude, derivative and added noise are the averages of $h_\Omega$, $\dw h_\Omega$ and $\nth(\Omega)$ over the spectrum of the pulse, and \eqref{eq:sigma2} holds with $|h_\Omega|^2$ and $\nth(\Omega)$ replaced by the squared modulus of the averaged amplitude and by the averaged noise, respectively; the resource gives $m=\bar NT/\langle w_\Omega\rangle$, with the average $\langle w_\Omega\rangle$ over the same spectrum. As $T\to\infty$, these averages converge to their values at the carrier frequency, for almost every carrier frequency if the detector spectrum is discontinuous, and \eqref{eq:Rsq} follows.

\emph{Comparison with a coherent drive---} For a coherent input, $r_{\rm sq}=0$ and $\sigma^2=1+2\nth$, and \eqref{eq:Rsq} gives $x_\Omega/q(\Omega)$, as in \eqref{eq:cohS}. The two inverse rates differ by
\begin{equation}
\label{eq:decomp}
\frac{q(\Omega)}{x_\Omega}-Q_2(\Omega)=\frac1{x_\Omega}-1\ge0,
\end{equation}
the contribution of the noise of the reflected input. It vanishes only on resonance with an impedance-matched port, where $h_\omega=0$. For a frequency-independent detector, both rates are largest there and coincide, $q^\star=q$, so that a resonant coherent drive attains \eqref{eq:etaboundS} up to a relative correction smaller than $1/(1+2\bar N)$, and nonclassical light offers no advantage for large $\bar N$. If the detector is quieter away from the resonance, the optimal frequency may lie off resonance, where squeezing removes the noise of the reflected input and improves on the best coherent drive.

\emph{Passive processing before the detector---} The bound also holds if the output passes a passive linear network---filters, interferometers, discarding of modes---before it reaches the detector, provided that the network acts on each frequency separately and that the detector acts identically on all modes at a given frequency. The detector then commutes with the network. In the Heisenberg picture, applying a passive transformation $V$ of the modes at a given frequency before and after the detector gives $\sqrt\eta\,V\vec c+\sqrt{1-\eta}\,\vec\xi$ and $V(\sqrt\eta\,\vec c+\sqrt{1-\eta}\,\vec\xi)$, respectively, which differ only by $\vec\xi$ being replaced by $V\vec\xi$. The two have the same statistics, because a product of identical thermal states is invariant under passive unitaries. After the detector, the network is part of the measurement, and its vacuum ports become thermal modes that do not depend on $\omega$ and carry no information. Discarding modes commutes with the detector trivially. The argument fails for active elements, such as a phase-sensitive amplifier, which squeeze or amplify the noise, and, for a frequency-dependent detector, for elements that shift the frequency of the light, which could move the signal to a quieter part of the detector spectrum.

\section{Critical resonator}
\label{sec:critical}

\subsection{Langevin equations and steady state}

We now turn to the critical protocol: the cavity is pumped parametrically, $\epsilon>0$, and the port input is in the vacuum. The reference frequency is half the frequency of the pump, and $\epsilon$ in \eqref{eq:Ham} is real, which fixes the reference for the phase $\theta$ of the local oscillator. Since both inputs, $\cin$ and $\bin$, are in the vacuum, they act on the cavity together as a single loss channel with the total rate $\gamma$. Accordingly, we write $\sqrt{\gamma_m}\,\cin+\sqrt{\gamma_l}\,\bin=\sqrt\gamma\,\ain$, where $\ain=(\sqrt{\gamma_m}\,\cin+\sqrt{\gamma_l}\,\bin)/\sqrt\gamma$ is a vacuum field normalized as the others, $[\ain(t),\ain^\dagger(t')]=\delta(t-t')$. With the pump, the Heisenberg--Langevin equation of the Hamiltonian \eqref{eq:Ham} contains the additional term $-i\epsilon\,a^\dagger$,
\begin{equation}
\label{eq:langevinCrit}
\dot a=-\Big(i\omega+\frac\gamma2\Big)a-i\epsilon\, a^\dagger+\sqrt\gamma\,\ain,
\end{equation}
while the input--output relation is that of \eqref{eq:langevin}. The Fourier component of $a^\dagger(t)$ at the frequency $\Omega$ is $a^\dagger[-\Omega]$, and the Fourier transform of \eqref{eq:langevinCrit} and of its Hermitian conjugate gives
\begin{multline}
\label{eq:lin}
\begin{pmatrix}\frac\gamma2-i\Omega+i\omega & i\epsilon\\[2pt] -i\epsilon & \frac\gamma2-i\Omega-i\omega\end{pmatrix}\begin{pmatrix}a[\Omega]\\[2pt] a^\dagger[-\Omega]\end{pmatrix}\\
=\sqrt\gamma\begin{pmatrix}\ain[\Omega]\\[2pt] \ain^\dagger[-\Omega]\end{pmatrix}.
\end{multline}
The determinant of this matrix is $(\gamma/2-i\Omega)^2-\mu^2$, with $\mu=\sqrt{\epsilon^2-\omega^2}$, which we write as
\begin{equation}
\label{eq:D}
D(\Omega)=(\lambda_--i\Omega)(\lambda_+-i\Omega),\qquad \lambda_\pm=\frac\gamma2\pm\mu.
\end{equation}
In the time domain, $-\lambda_\pm$ are the eigenvalues of the linear dynamics \eqref{eq:langevinCrit}: deviations from the steady state decay at the rates $\lambda_\pm$. The steady state exists as long as $\lambda_->0$, i.e., below the threshold $\epsilon<\ec=\sqrt{\omega^2+\gamma^2/4}$, and it is reached after a time of order $1/\lambda_-$. We consider $\omega<\epsilon<\ec$, where $\mu$ is real; this includes the vicinity of the threshold that we are interested in. Note that $\lambda_-\lambda_+=\ec^2-\epsilon^2\equiv\Delta$, the distance to the threshold, and $\lambda_-+\lambda_+=\gamma$. Inverting the matrix in \eqref{eq:lin} gives
\begin{multline}
\label{eq:asol}
\begin{pmatrix}a[\Omega]\\[2pt] a^\dagger[-\Omega]\end{pmatrix}=\frac{\sqrt\gamma}{D(\Omega)}\\
\times\begin{pmatrix}\frac\gamma2-i\Omega-i\omega & -i\epsilon\\[2pt] i\epsilon & \frac\gamma2-i\Omega+i\omega\end{pmatrix}\begin{pmatrix}\ain[\Omega]\\[2pt] \ain^\dagger[-\Omega]\end{pmatrix}.
\end{multline}
The inputs are in the vacuum and the dynamics is linear, so the steady state is Gaussian with zero mean. Its photon number follows from \eqref{eq:asol}: only the term with $\ain^\dagger$ contributes to the normally ordered expectation value, and
\begin{equation}
\label{eq:Nbar}
\begin{aligned}
\bar N=\langle a^\dagger a\rangle&=\frac{\gamma\epsilon^2}{2\pi}\int\frac{d\Omega}{(\Omega^2+\lambda_-^2)(\Omega^2+\lambda_+^2)}\\
&=\frac{\gamma\epsilon^2}{2\lambda_-\lambda_+(\lambda_-+\lambda_+)}=\frac{\epsilon^2}{2\Delta}.
\end{aligned}
\end{equation}
The photon number diverges at threshold, while $\lambda_-=\Delta/\lambda_+\simeq\Delta/\gamma$ vanishes as $1/\bar N$; this is the critical slowing down.

\subsection{Homodyne spectrum -- exact formulas}

Let us start by defining the homodyne current of the output field (before the detector), $I^\theta_{\rm out}=e^{-i\theta}\cout+e^{i\theta}\cout^\dagger$, which is a stationary process with the spectrum
\begin{equation}
\label{eq:Sdef}
S^\theta_{\rm out}(\Omega)=\int d\tau\,e^{i\Omega\tau}\,\langle I^\theta_{\rm out}(t+\tau)\,I^\theta_{\rm out}(t)\rangle,
\end{equation}
normalized such that the vacuum gives $S^\theta_{\rm out}=1$.
For the Fourier components, ${I^\theta_{\rm out}[\Omega]=e^{-i\theta}\cout[\Omega]+e^{i\theta}\cout^\dagger[-\Omega]}$, the definition means ${\langle I^\theta_{\rm out}[\Omega]\,I^\theta_{\rm out}[\Omega']\rangle=S^\theta_{\rm out}(\Omega)\,\delta(\Omega+\Omega')}$. We express $I^\theta_{\rm out}[\Omega]$ through the input fields, using $\cout=\sqrt{\gamma_m}\,a-\cin$, \eqref{eq:asol} and $\sqrt\gamma\,\ain=\sqrt{\gamma_m}\,\cin+\sqrt{\gamma_l}\,\bin$. Because the pump couples $a$ to $a^\dagger$, both $\cout[\Omega]$ and $\cout^\dagger[-\Omega]$ contain annihilation as well as creation operators. Collecting the terms with the annihilation operators $\cin[\Omega]$ and $\bin[\Omega]$ from both of them gives
\begin{equation}
\label{eq:coef}
\Big[\frac{\gamma_mP(\Omega)}{D(\Omega)}-e^{-i\theta}\Big]\cin[\Omega]+\frac{\sqrt{\gamma_l\gamma_m}\,P(\Omega)}{D(\Omega)}\,\bin[\Omega],
\end{equation}
where $P(\Omega)=e^{-i\theta}(\gamma/2-i\Omega-i\omega)+i\epsilon\, e^{i\theta}$. The terms with the creation operators follow from $I^\theta_{\rm out}[\Omega]^\dagger=I^\theta_{\rm out}[-\Omega]$. For vacuum inputs, only the products of an annihilation operator with a creation operator to its right contribute to $\langle I^\theta_{\rm out}[\Omega]\,I^\theta_{\rm out}[\Omega']\rangle$, so $S^\theta_{\rm out}(\Omega)$ is the sum of the squared moduli of the coefficients in \eqref{eq:coef}:
\begin{equation}
\begin{aligned}
S^\theta_{\rm out}(\Omega)&=\Big|\frac{\gamma_mP}{D}-e^{-i\theta}\Big|^2+\frac{\gamma_l\gamma_m|P|^2}{|D|^2}\\
&=1+\gamma_m\,\frac{\gamma|P|^2-2\,\mathrm{Re}\big(e^{i\theta}PD^*\big)}{|D|^2}.
\end{aligned}
\end{equation}
Expanding, the numerator is $2\gamma\epsilon(\epsilon-\omega\cos2\theta)-\epsilon\sin2\theta\,(\gamma^2/2+2\mu^2+2\Omega^2)$, and $|D|^2=(\Omega^2+\lambda_-^2)(\Omega^2+\lambda_+^2)$. Since the numerator is linear in $\Omega^2$, the spectrum decomposes into two Lorentzians, whose weights are obtained by evaluating the numerator at $\Omega^2=-\lambda_\mp^2$ and dividing by $\pm(\lambda_+^2-\lambda_-^2)=\pm2\gamma\mu$:
\begin{equation}
\label{eq:Sout}
S^\theta_{\rm out}(\Omega)=1+\frac{g_\theta}{\Omega^2+\lambda_-^2}-\frac{g_{-\theta}}{\Omega^2+\lambda_+^2},
\end{equation}
where
\begin{equation}
\label{eq:gtheta}
g_\theta=\frac{\gamma_m\epsilon}{\mu}\big(\epsilon-\omega\cos2\theta-\mu\sin2\theta\big)
\end{equation}
is the line strength of the main text, and $g_{-\theta}$ is obtained by $\theta\to-\theta$.

Consistently with the main text, the homodyne current of the detected field, $I_\theta=e^{-i\theta}\cdet+e^{i\theta}\cdet^\dagger$, and its spectrum $S_\theta(\Omega)$, defined as in \eqref{eq:Sdef}, are denoted without the subscript ``det''. For a frequency-independent detector, the output part of this current is multiplied by $\sqrt\eta$, and the noise field $\xi$ contributes $(1-\eta)[1+2\nth/(1-\eta)]=1-\eta+2\nth$ to the spectrum, so that
\begin{equation}
\label{eq:Sexact}
\begin{aligned}
S_\theta(\Omega)&=\eta\,S^\theta_{\rm out}(\Omega)+1-\eta+2\nth\\
&=\eta\bigg[q+\frac{g_\theta}{\Omega^2+\lambda_-^2}-\frac{g_{-\theta}}{\Omega^2+\lambda_+^2}\bigg],
\end{aligned}
\end{equation}
which is Eq.~\mref{eq:Slor} of the main text. This expression is exact below threshold; a frequency-dependent detector is treated in Sec.~\ref{sec:freqdep}.

We now fix the phase $\theta$ of the local oscillator. It changes only the line strengths in \eqref{eq:Sexact}, not the widths $\lambda_\pm$, and we choose it such that the narrow line is strongest, which makes the protocol robust to the detector noise. By \eqref{eq:gtheta}, this is the case for $\cos2\theta=-\omega/\epsilon$ and $\sin2\theta=-\mu/\epsilon$, at which
\begin{equation}
\label{eq:gopt}
g_\theta=\frac{2\gamma_m\epsilon^2}{\mu},\qquad g_{-\theta}=\frac{2\gamma_m\omega^2}{\mu}.
\end{equation}
Denoting this phase by $\theta_{\rm opt}$, Eq.~\eqref{eq:gtheta} can be written as
\begin{equation}
\label{eq:gcos}
g_\theta=g_{\max}\cos^2(\theta-\theta_{\rm opt}),\qquad g_{\max}=\frac{2\gamma_m\epsilon^2}{\mu}.
\end{equation}
The phase $\theta_{\rm opt}$ depends on $\omega$, whereas during the measurement the local oscillator is fixed, so the Fisher information involves the partial derivative $\dw g_\theta$ at fixed $\theta$. Nevertheless, since $\partial_\theta g_\theta=0$ at the maximum, this partial derivative equals the total derivative of \eqref{eq:gopt} with respect to $\omega$. The information about $\omega$ is carried mainly by the width of the line:
\begin{equation}
\label{eq:rho}
\zeta\equiv\frac{\dw\ln g_\theta}{\dw\ln\lambda_-}=\frac{\lambda_-}{\mu}\ll1 .
\end{equation}
This choice of $\theta$ does not maximize the Fisher information exactly, but it is easy to calibrate and, as we show below, attains the bound to leading order in $\bar N$.

The current $I_\theta(t)$ is a stationary Gaussian process; its values at different times commute, so it is a classical stochastic process. For a record of duration $T$, long compared with the correlation time $1/\lambda_-$, the Fourier components $T^{-1/2}\int_0^TI_\theta(t)\,e^{i\Omega_kt}dt$ at the frequencies $\Omega_k=2\pi k/T$ are, asymptotically, independent complex Gaussian variables with the variances $S_\theta(\Omega_k)$, and those at $-\Omega_k$ are their complex conjugates~\cite{whittle1953estimation}. The Fisher information of a complex Gaussian variable with the variance $S$ is $(\dw S/S)^2$. Summing over the independent components, $\Omega_k>0$, and replacing the sum by an integral, $\sum_k\to(T/2\pi)\int_0^\infty d\Omega$, we obtain the Whittle formula
\begin{equation}
\label{eq:whittle}
\frac FT=\frac1{4\pi}\int_{-\infty}^{\infty}d\Omega\,\bigg(\frac{\dw S_\theta}{S_\theta}\bigg)^2 .
\end{equation}
Together with the exact spectrum \eqref{eq:Sexact}, the Whittle formula is asymptotically exact for long records, $T\gg1/\lambda_-$; the approximations made below concern only the evaluation of the integral.
The floor $\eta q=1+2\nth$ enters only through $S_\theta$ in the denominator. The same holds for any noise added after the cavity that is Gaussian, stationary and independent of $\omega$: with its spectral density $y(\Omega)$ referred to the cavity output, $S_\theta=\eta\,[S^\theta_{\rm out}+y]$, and each Fourier mode contributes $(\dw S^\theta_{\rm out}/S^\theta_{\rm out})^2\,[S^\theta_{\rm out}/(S^\theta_{\rm out}+y)]^2$, i.e., the contribution for an ideal detector reduced by the factor $[S^\theta_{\rm out}/(S^\theta_{\rm out}+y)]^2\le1$. For the detector \eqref{eq:detector} with a frequency-independent efficiency, $y=q(\Omega)-1$.

\subsection{Approximate analytical formulas close to threshold}

Close to threshold, the two Lorentzians in \eqref{eq:Sexact} live on very different frequency scales, $\lambda_-\ll\lambda_+\simeq\gamma$. In the region of the narrow line, $|\Omega|\ll\gamma$, the broad one is a nearly constant offset, and the spectrum reduces to a single Lorentzian line of width $\lambda_-$ on top of the floor,
\begin{equation}
\label{eq:SlorS}
S_\theta(\Omega)\simeq\eta\bigg[q+\frac{g_\theta}{\Omega^2+\lambda_-^2}\bigg].
\end{equation}
We assume that the part of the spectrum at $|\Omega|\sim\gamma$ lies below the floor and that the line stands far above it,
\begin{equation}
\label{eq:conditions}
\begin{aligned}
\beta&\equiv\frac{g_\theta}{q\gamma^2}\ll1,\\
\kappa&=\frac{g_\theta}{q\lambda_-^2}\gg1;
\end{aligned}
\end{equation}
note that $\kappa=\beta\gamma^2/\lambda_-^2$. The first condition justifies \eqref{eq:SlorS}: for $|\Omega|\ll\gamma$, the second Lorentzian in \eqref{eq:Sexact} and its derivative are of order $\eta q\beta$ and $\eta q\beta\omega/\gamma^2$, respectively, as follows from \eqref{eq:gopt}, so in the region of the line they are negligible compared with the floor and with the derivative of the line. With $z=\Omega/\lambda_-$, Eq.~\eqref{eq:SlorS} and its derivative read
\begin{equation}
\begin{aligned}
S_\theta&\simeq\eta q\bigg[1+\frac{\kappa}{1+z^2}\bigg],\\
\dw S_\theta&\simeq\eta q\,\kappa\,\bigg[\frac{\dw\ln g_\theta}{1+z^2}-\frac{2\,\dw\ln\lambda_-}{(1+z^2)^2}\bigg].
\end{aligned}
\end{equation}
Neglecting the change of the line strength, $\dw\ln g_\theta=0$, and using $(1+z^2)/\kappa=q(\Omega^2+\lambda_-^2)/g_\theta$, the logarithmic derivative becomes
\begin{equation}
\label{eq:ratioS}
\frac{\dw S_\theta}{S_\theta}\simeq-\frac{2\lambda_-^2}{\Omega^2+\lambda_-^2}\,\frac{\dw\lambda_-}{\lambda_-}\,\frac{1}{1+q(\Omega^2+\lambda_-^2)/g_\theta},
\end{equation}
Eq.~\mref{eq:ratio} of the main text. In general, \eqref{eq:whittle} gives
\begin{equation}
\label{eq:Fline}
\frac FT\simeq\frac{\lambda_-}{4\pi}\int_{-\infty}^{\infty}dz\,\frac{\kappa^2\big[2\,\dw\ln\lambda_-/(1+z^2)-\dw\ln g_\theta\big]^2}{(1+z^2+\kappa)^2}.
\end{equation}
The integrand decays once the line has dropped below the floor, at $|z|\gtrsim\sqrt\kappa$, i.e., at $|\Omega|\gtrsim\sqrt\beta\,\gamma$, well inside the region $|\Omega|\ll\gamma$, so the dropped terms are indeed small wherever the integrand is appreciable. Dropping the constant offset shifts the effective floor, and hence $\kappa$, by a fraction of order $\beta$, which changes \eqref{eq:Fline} by a relative amount of order $\beta/\kappa$. Beyond the line, $S_\theta$ approaches the floor, and the derivative of the second Lorentzian, of order $\eta q\beta\omega/\gamma^2$ over a range of width $\sim\gamma$, adds a fraction of order $\beta^2\lambda_-/\gamma$. Finally, in the tails of the line, where its derivative is dominated by the change of the line strength, the derivative of the second Lorentzian has the opposite sign; their cross term removes a fraction of order $\beta^{3/2}\lambda_-/\gamma$. These corrections are small compared with the terms $4/\kappa$ and $\lambda_-/\gamma$ that we keep below, and we neglect them.

The integral in \eqref{eq:Fline} is elementary. With $r=\sqrt{1+\kappa}$ and $\zeta$ from \eqref{eq:rho},
\begin{multline}
\label{eq:Fclosed}
\frac FT\simeq\frac{\lambda_-}{2}\,(\dw\ln\lambda_-)^2\;\frac{(r-1)^2}{r^3}\\
\times\bigg[\frac{r^2+3r+1}{r+1}-\zeta\,(2r+1)+\frac{\zeta^2(r+1)^2}{4}\bigg].
\end{multline}
For $\kappa\gg1$, the three terms in the brackets, multiplied by $(r-1)^2/r^3$, are $1-4/\kappa+5\kappa^{-3/2}$, $-\zeta\,(2-3\kappa^{-1/2})$ and $\zeta^2\kappa^{1/2}/4$, up to higher orders in $\kappa^{-1/2}$. The prefactor is $\frac{\lambda_-}2(\dw\ln\lambda_-)^2=(\dw\lambda_-)^2/(2\lambda_-)=\omega^2/(2\mu^2\lambda_-)$. Using $\lambda_-=\Delta/\lambda_+$, $\Delta=\epsilon^2/(2\bar N)$ from \eqref{eq:Nbar}, $\lambda_+=\gamma-\lambda_-$ and $\mu=\gamma/2-\lambda_-$,
\begin{equation}
\begin{aligned}
\frac{\omega^2}{2\mu^2\lambda_-}&=\frac{4\bar N}{\gamma}\cdot\frac{\omega^2}{\epsilon^2}\cdot\frac{1-\lambda_-/\gamma}{(1-2\lambda_-/\gamma)^2},\\
\zeta&=\frac{2\lambda_-/\gamma}{1-2\lambda_-/\gamma}.
\end{aligned}
\end{equation}
Keeping the terms of first order in $\lambda_-/\gamma$ and $1/\kappa$, we obtain
\begin{equation}
\label{eq:Ffirst}
\frac FT\simeq\frac{4\bar N}{\gamma}\cdot\frac{\omega^2}{\epsilon^2}\cdot\Big(1-\frac{\lambda_-}{\gamma}\Big)\Big(1-\frac4\kappa\Big).
\end{equation}
The leading neglected terms in \eqref{eq:Fclosed} are, relative to the prefactor, $5\kappa^{-3/2}$, $3\zeta\kappa^{-1/2}\simeq6(\lambda_-/\gamma)\kappa^{-1/2}$ and $\zeta^2\kappa^{1/2}/4\simeq(\lambda_-/\gamma)^2\kappa^{1/2}$; all of them are positive. The expansion of the prefactor and of $\zeta$ to first order in $\lambda_-/\gamma$ neglects, in addition, the negative term $-12(\lambda_-/\gamma)^2$. Finally, $\epsilon^2=2\bar N\Delta$ and $\ec^2=\epsilon^2+\Delta$ give $\omega^2/\epsilon^2=(\omega^2/\ec^2)\,[1+1/(2\bar N)]$, and $\lambda_-/\gamma=\Delta/(\gamma\lambda_+)\simeq\ec^2/(2\gamma^2\bar N)$. Up to a relative correction $1/(2\bar N)$, which is small compared with $\lambda_-/\gamma$ when $\omega\gg\gamma$, Eq.~\eqref{eq:Ffirst} thus becomes
\begin{equation}
\label{eq:FcompactS}
\frac{F}{T}\simeq\frac{4\bar N}{\gamma}\cdot\frac{\omega^2}{\ec^2}\cdot\bigg(1+\frac{\ec^2}{2\gamma^2\bar N}\bigg)^{-1}\cdot\bigg(1-\frac{4}{\kappa}\bigg),
\end{equation}
Eq.~\mref{eq:Fcompact} of the main text.

\subsection{Frequency-dependent detection}
\label{sec:freqdep}

We now generalize \eqref{eq:Sexact} to a detector with
frequency-dependent efficiency and added noise.
Since the measured quadrature involves two sidebands
at $\pm\Omega$, an asymmetric detection efficiency
mixes orthogonal quadratures of the cavity output.
Using \eqref{eq:detector} and the symmetry of the
output photon spectrum under $\Omega\to-\Omega$,
we obtain
\begin{multline}
\label{eq:Sfreq}
S_\theta(\Omega)=1+2\bar n_{\rm th}(\Omega)
+\eta_\parallel(\Omega)
\big[S_\theta^{\rm out}(\Omega)-1\big]\\
+\eta_\perp(\Omega)
\big[S_{\theta+\pi/2}^{\rm out}(\Omega)-1\big],
\end{multline}
where
\begin{align}
\eta_{\parallel,\perp}(\Omega)
&=\frac{\big[\sqrt{\eta(\Omega)}
\pm\sqrt{\eta(-\Omega)}\big]^2}{4},\\
\bar n_{\rm th}(\Omega)
&=\frac{\nth(\Omega)+\nth(-\Omega)}{2}.
\end{align}

As in the frequency-independent case, we take the
derivative with respect to $\omega$ at fixed $\theta$
and then evaluate it at $\theta=\theta_{\rm opt}$.
By \eqref{eq:gcos}, both the strength of the narrow
line in the orthogonal quadrature and its derivative
vanish at this angle,
\begin{equation}
g_{\theta_{\rm opt}+\pi/2}=0,\qquad
\left.\dw g_{\theta+\pi/2}\right|_{\theta=\theta_{\rm opt}}=0.
\end{equation}
The orthogonal quadrature therefore contributes only
to the broad Lorentzian and its derivative, which are
negligible close to criticality. Since the overall
factor $\eta_\parallel(\Omega)$ cancels in the
logarithmic derivative entering \eqref{eq:whittle},
the detector affects the leading contribution to the
Fisher information through the effective noise figure
\begin{equation}
q_{\rm eff}(\Omega)
=\frac{1+2\bar n_{\rm th}(\Omega)}
{\eta_\parallel(\Omega)}.
\end{equation}
For smooth detector characteristics and $\eta(0)>0$,
we have
\begin{equation}
q_{\rm eff}(\Omega)=q(0)+O(\Omega^2),
\qquad
q(0)=\frac{1+2\nth(0)}{\eta(0)}.
\end{equation}
Since critical slowing down concentrates the information
at $|\Omega|\lesssim\lambda_-$, the detector enters the
leading-order Fisher information only through $q(0)$,
irrespective of the symmetry of its response.

\begin{figure*}[t]
\includegraphics[width=\textwidth]{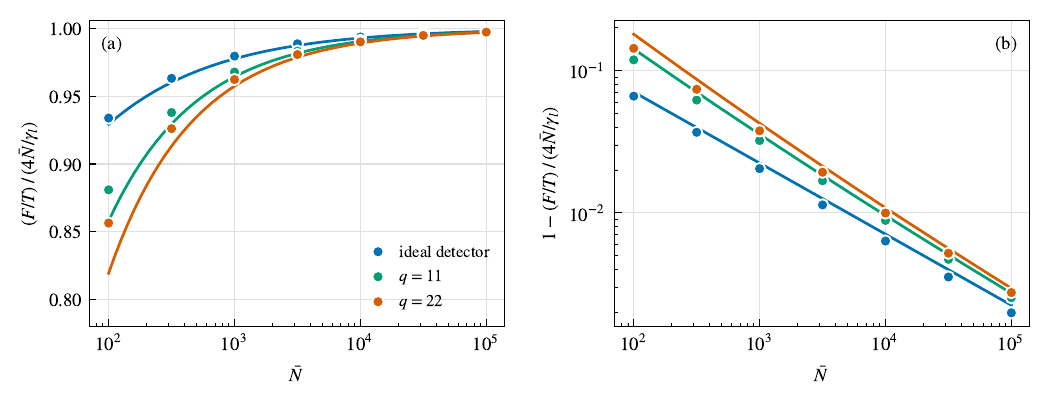}
\caption{Fisher information of homodyne detection of the critical output at the optimal working point, (a) in units of the bound $4\bar N/\gamma_l$ (dashed line) and (b) as the distance from the bound, for an ideal detector and for detectors with $q=11$ and $q=22$, which add five and about ten quanta of noise referred to the cavity output ($\eta=0.5$ with $\nth=2.25$ and $\nth=5$). Solid lines: Eq.~\eqref{eq:critoptS}, i.e., Eq.~\mref{eq:critopt} of the main text. Dots: exact numerical maximum of the Whittle integral \eqref{eq:whittle} with the exact spectrum \eqref{eq:Sexact} over $\omega$ and $\gamma_m$ at fixed $\bar N$, with $\epsilon$ fixed by \eqref{eq:Nbar} and the phase of the local oscillator that maximizes $g_\theta$; the optimal parameters and the resulting values are listed in Table~\ref{tab:numerics}. With the two noisy detectors, a coherent drive of a linear resonator reaches only $1/q=0.091$ and $0.045$ of the bound, Eq.~\mref{eq:coh}, and, by Eq.~\mref{eq:etabound}, no input can exceed these values by more than $0.5\%$ for $\bar N\ge10^2$.}
\label{fig:numerics}
\end{figure*}

\begin{table*}[t]
\caption{Exact optimum shown by the dots in Fig.~\ref{fig:numerics}. For each $\bar N$, $\omega$ and $\gamma_m$ maximize the Whittle integral \eqref{eq:whittle} with the exact spectrum \eqref{eq:Sexact}, with $\epsilon$ fixed by \eqref{eq:Nbar} and the local oscillator at the phase that maximizes $g_\theta$, $\cos2\theta=-\omega/\epsilon$ and $\sin2\theta=-\mu/\epsilon$. The parameters $\omega$ and $\gamma_m$ are given in units of $\gamma_l$, and the Fisher information $F/T$ in units of the bound $4\bar N/\gamma_l$. The noisy detectors have $\eta=0.5$ and $\nth=2.25$ ($q=11$) or $\nth=5$ ($q=22$).}
\label{tab:numerics}
\begin{ruledtabular}
\begin{tabular}{cccccccccc}
 & \multicolumn{3}{c}{ideal detector} & \multicolumn{3}{c}{$q=11$} & \multicolumn{3}{c}{$q=22$}\\
\cline{2-4}\cline{5-7}\cline{8-10}
$\bar N$ & $\omega$ & $10^3\gamma_m$ & $F/T$ & $\omega$ & $10^3\gamma_m$ & $F/T$ & $\omega$ & $10^3\gamma_m$ & $F/T$\\
\hline
$10^{2}$ & 3.272 & 16.54 & 0.9339 & 2.443 & 35.75 & 0.8810 & 2.249 & 46.09 & 0.8565 \\
$10^{2.5}$ & 4.374 & 7.833 & 0.9632 & 3.337 & 16.10 & 0.9379 & 3.089 & 20.82 & 0.9261 \\
$10^{3}$ & 5.829 & 3.758 & 0.9796 & 4.557 & 7.214 & 0.9678 & 4.256 & 9.355 & 0.9623 \\
$10^{3.5}$ & 7.753 & 1.836 & 0.9886 & 6.201 & 3.215 & 0.9832 & 5.846 & 4.175 & 0.9807 \\
$10^{4}$ & 10.30 & 0.9173 & 0.9937 & 8.398 & 1.426 & 0.9912 & 7.991 & 1.851 & 0.9900 \\
$10^{4.5}$ & 13.69 & 0.4698 & 0.9965 & 11.32 & 0.6307 & 0.9953 & 10.86 & 0.8155 & 0.9948 \\
$10^{5}$ & 18.20 & 0.2466 & 0.9980 & 15.21 & 0.2785 & 0.9975 & 14.70 & 0.3578 & 0.9973 \\
\end{tabular}
\end{ruledtabular}
\end{table*}

\subsection{Optimization}
\label{sec:opt}

At fixed $\bar N$ and $\gamma_l$, we maximize \eqref{eq:FcompactS} over $\omega$ and $\gamma_m$; here and below, $q$ stands for $q(0)$. The optimum lies at $\omega\gg\gamma$ and $\gamma_m\ll\gamma_l$, and we keep each correction to leading order: $4\bar N/\gamma\simeq(4\bar N/\gamma_l)(1-\gamma_m/\gamma_l)$, $\omega^2/\ec^2\simeq1-\gamma_l^2/(4\omega^2)$, $\lambda_-/\gamma\simeq\omega^2/(2\gamma_l^2\bar N)$, and, from \eqref{eq:gopt} and $\lambda_-=\epsilon^2/(2\bar N\lambda_+)$,
\begin{equation}
\kappa=\frac{8\gamma_m\bar N^2\lambda_+^2}{q\,\mu\,\epsilon^2}\simeq\frac{16\gamma_l\gamma_m\bar N^2}{q\,\omega^2}.
\end{equation}
This gives
\begin{equation}
\label{eq:Fopt}
\frac FT\simeq\frac{4\bar N}{\gamma_l}\bigg[1-\frac{\gamma_m}{\gamma_l}-\frac{\gamma_l^2}{4\omega^2}-\frac{\omega^2}{2\gamma_l^2\bar N}-\frac{q\,\omega^2}{4\gamma_l\gamma_m\bar N^2}\bigg].
\end{equation}
The first and the last correction compete over $\gamma_m$: their sum is minimal at $\gamma_m=(\omega/2\bar N)\sqrt q$, where it equals $(\omega/\gamma_l\bar N)\sqrt q$. The two middle corrections compete over $\omega$: their sum is minimal at $\omega=\gamma_l(\bar N/2)^{1/4}$, where it equals $1/\sqrt{2\bar N}$. The $\omega$-dependence of the remaining term shifts this optimum only at higher order. This gives the working point quoted in the main text,
\begin{equation}
\label{eq:optpoint}
\omega\simeq\gamma_l\Big(\frac{\bar N}{2}\Big)^{1/4},\qquad \gamma_m\simeq\frac{\gamma_l\sqrt q}{2^{5/4}\,\bar N^{3/4}}.
\end{equation}
The pump amplitude that gives the photon number $\bar N$ follows from \eqref{eq:Nbar}, ${\epsilon=\ec\sqrt{2\bar N/(1+2\bar N)}}$; at this point, ${\epsilon\simeq\gamma_l(\bar N/2)^{1/4}}$, just below the threshold, ${\ec-\epsilon\simeq\ec/(4\bar N)\simeq2^{-9/4}\gamma_l\bar N^{-3/4}}$. Further, $\lambda_-/\gamma\simeq(8\bar N)^{-1/2}$, $\zeta\simeq2\lambda_-/\gamma$, and
\begin{equation}
\label{eq:kappabeta}
\begin{aligned}
\kappa&\simeq\frac{2^{13/4}\,\bar N^{3/4}}{\sqrt q},\\
\beta&=\kappa\Big(\frac{\lambda_-}{\gamma}\Big)^2\simeq\frac{2^{1/4}}{\bar N^{1/4}\sqrt q},
\end{aligned}
\end{equation}
so both conditions \eqref{eq:conditions} hold for large $\bar N$; for a noisy detector, $q\gg1$, $\beta$ is small already at moderate $\bar N$.

\emph{Expansion at the working point---} Inserting \eqref{eq:optpoint} into \eqref{eq:Fclosed}, we keep all terms up to the order $\bar N^{-3/4}$. Besides those in \eqref{eq:Fopt}, this includes the positive term $\zeta^2\kappa^{1/2}/4\simeq(\lambda_-/\gamma)^2\kappa^{1/2}$ of \eqref{eq:Fclosed}, neglected in \eqref{eq:Ffirst}, which is of order $\bar N^{-5/8}$ at the working point. It describes the information carried by the change of the line strength with $\omega$, which is collected in the tails of the line, as long as they exceed the floor. We obtain
\begin{multline}
\label{eq:Fexp}
\frac FT\simeq\frac{4\bar N}{\gamma_l}\bigg[1-\frac1{\sqrt{2\bar N}}+\frac{1}{2^{11/8}\,q^{1/4}\,\bar N^{5/8}}\\
-\frac{\sqrt q}{2^{1/4}\,\bar N^{3/4}}\bigg].
\end{multline}
The last two terms depend on the detector. For an ideal detector, $q=1$, they sum to $2^{-11/8}\bar N^{-5/8}-2^{-1/4}\bar N^{-3/4}$, which is positive for $\bar N>2^9\simeq500$. The loss due to imperfect detection is the decrease of these two terms relative to an ideal detector,
\begin{equation}
\label{eq:loss}
\frac{\sqrt q-1}{2^{1/4}\,\bar N^{3/4}}+\frac{1-q^{-1/4}}{2^{11/8}\,\bar N^{5/8}}\ge0.
\end{equation}
It vanishes for $q=1$ and decays faster than the correction $1/\sqrt{2\bar N}$, which is present also for an ideal detector. Subtracting \eqref{eq:loss} from the ideal-detector value $1-1/\sqrt{2\bar N}$, i.e., omitting the sum of the last two terms of \eqref{eq:Fexp} for $q=1$, gives Eq.~\mref{eq:critopt} of the main text,
\begin{multline}
\label{eq:critoptS}
\frac FT\gtrsim\frac{4\bar N}{\gamma_l}\bigg[1-\frac1{\sqrt{2\bar N}}-\frac{\sqrt q-1}{2^{1/4}\,\bar N^{3/4}}\\
-\frac{1-q^{-1/4}}{2^{11/8}\,\bar N^{5/8}}\bigg].
\end{multline}
For $\bar N>2^9$, the omitted sum is positive, and \eqref{eq:critoptS} lies below \eqref{eq:Fexp}.

Figure~\ref{fig:numerics} compares \eqref{eq:critoptS} with the exact optimum of the Whittle integral \eqref{eq:whittle}, computed with the exact spectrum \eqref{eq:Sexact} at the phase that maximizes $g_\theta$ and maximized numerically over $\omega$ and $\gamma_m$ at each $\bar N$. Table~\ref{tab:numerics} lists the optimal parameters and the resulting values. Equation~\eqref{eq:critoptS} lies below the exact optimum at all $\bar N$ and for all three detectors, by less than $0.005$ for $\bar N\ge10^3$, so it is a lower bound on the optimum in this range. This is consistent with the following observations. First, \eqref{eq:critoptS} is evaluated at the approximate working point \eqref{eq:optpoint}, whereas the exact optimum is maximized numerically, which can only raise it. Second, the largest term of \eqref{eq:Fclosed} omitted in \eqref{eq:Fexp}, $3\zeta\kappa^{-1/2}\simeq6(\lambda_-/\gamma)\kappa^{-1/2}$, of order $\bar N^{-7/8}$, is positive, although not all omitted terms are: the cross term with the second Lorentzian, of order $\beta^{3/2}\lambda_-/\gamma$, also $\propto\bar N^{-7/8}$, and the term $-12(\lambda_-/\gamma)^2$ are negative. Third, for an ideal detector, \eqref{eq:critoptS} reduces to $1-1/\sqrt{2\bar N}$, and the exact distance from the bound is smaller than $1/\sqrt{2\bar N}$ by $6$--$12\%$ for $\bar N=10^2$--$10^5$. For the noisy detectors, the exact distance from the bound is smaller than predicted by \eqref{eq:critoptS} by $16$--$21\%$ at $\bar N=10^2$ and by $7$--$11\%$ for $\bar N\ge10^3$. Equation~\eqref{eq:critoptS} thus captures the leading corrections to the bound.

\subsection{Error in the phase of the local oscillator}
\label{sec:phase}

A static error $\delta\theta=\theta-\theta_{\rm opt}$ of the phase of the local oscillator changes neither $\lambda_\pm$ nor the floor, but, by \eqref{eq:gcos}, it lowers the narrow line by the factor $\cos^2\delta\theta$, so that $\kappa\to\kappa\cos^2\delta\theta$. In \eqref{eq:FcompactS}, $4/\kappa$ then becomes $4/(\kappa\cos^2\delta\theta)=4(1+\tan^2\delta\theta)/\kappa$, i.e., the error costs the additional fraction $4\tan^2\delta\theta/\kappa$ of the information, as long as the line still stands far above the floor, $\kappa\cos^2\delta\theta\gg1$, i.e., $\tan^2\delta\theta\ll\kappa$. The error also changes the slope of the line strength. Since $\theta_{\rm opt}$ depends on $\omega$, with $\dw\theta_{\rm opt}=-1/(2\mu)$, Eq.~\eqref{eq:gcos} gives $\dw\ln g_\theta=\dw\ln g_{\max}-\tan(\delta\theta)/\mu$, so that $\zeta\to\zeta-(\lambda_-/\omega)\tan\delta\theta$. By \eqref{eq:Fclosed}, this changes the information by the fraction $2(\lambda_-/\omega)\tan\delta\theta$, which may have either sign. At the working point \eqref{eq:optpoint}, $\kappa\lambda_-/\omega\simeq4/\sqrt q$, so the total fractional change,
\begin{equation}
\label{eq:dtheta}
\frac{\delta F}{F}\simeq\frac{1}{\kappa}\bigg(\frac{8\tan\delta\theta}{\sqrt q}-4\tan^2\delta\theta\bigg),
\end{equation}
is of order $1/\kappa$ for any $\delta\theta$. For example, at the working point of Fig.~\mfig{fig:spectrum}(a) of the main text, an error $|\delta\theta|=0.1$ changes the exact Fisher information by less than $0.05\%$.

\subsection{Unknown gain and noise of the detection chain}
\label{sec:fit}

The heights of the line and of the floor depend on the gain of the detection chain, on $\eta$ and on $\nth$, which need not be known: they can be fitted from the same record, together with $\omega$. We write the spectrum as $S_\theta=f+c\,\eta\,(S^\theta_{\rm out}-1)$ and treat the floor $f$ and the scale $c$ of the line as nuisance parameters, with the true values $f=\eta q$ and $c=1$. For the three parameters $\omega$, $c$ and $f$, the Whittle formula generalizes to the Fisher matrix
\begin{equation}
\label{eq:Fab}
F_{ab}=\frac T{4\pi}\int\partial_a\ln S_\theta\,\partial_b\ln S_\theta\,d\Omega,\qquad a,b\in\{\omega,c,f\},
\end{equation}
whose element $F_{\omega\omega}$ is given by \eqref{eq:whittle}; the derivative with respect to $\omega$ is taken at fixed $c$ and $f$. When $c$ and $f$ are unknown, the Fisher information about $\omega$ is reduced to
\begin{equation}
\label{eq:Fnuis}
F^{\rm (n)}_{\omega\omega}=F_{\omega\omega}-\sum_{a,b\in\{c,f\}}F_{\omega a}\,(F_{\rm n}^{-1})_{ab}\,F_{b\omega}=\frac1{(F^{-1})_{\omega\omega}},
\end{equation}
where $F_{\rm n}$ is the block of $F$ for $c$ and $f$. Its inverse bounds the variance of any locally unbiased estimator of $\omega$ when $c$ and $f$ are estimated from the same record, and a joint maximum-likelihood fit of $\omega$, $c$ and $f$ attains this bound for a long record. We evaluate \eqref{eq:Fnuis} directly and do not simulate fits. The floor is determined by the record over the whole detection bandwidth, which is much larger than $\lambda_-$, and fitting it costs a negligible amount of information: in Table~\ref{tab:fit}, where the integrals extend over $|\Omega|\le3\times10^3\gamma$, less than $2\times10^{-5}$ of it. The scale of the line is determined by its tails, $\lambda_-\ll|\Omega|\lesssim\lambda_-\sqrt\kappa$, where the line still exceeds the floor but no longer depends on $\lambda_-$. For the Lorentzian \eqref{eq:SlorS} with $\kappa\gg1$, neglecting the change of $g_\theta$, the Fisher matrix \eqref{eq:Fab} for $\ln\lambda_-$ and $\ln c$ is
\begin{equation}
\label{eq:Ffit}
F_{(\ln\lambda_-,\,\ln c)} \simeq \frac{\lambda_-T}{2}\begin{pmatrix}1&-1\\-1&\sqrt\kappa/4\end{pmatrix},
\end{equation}
so, by \eqref{eq:Fnuis}, fitting the scale reduces the information about $\lambda_-$ by the factor $1-4/\sqrt\kappa$, instead of $1-4/\kappa$ in \eqref{eq:FcompactS}. At the working point \eqref{eq:optpoint}, $4/\sqrt\kappa\simeq2^{3/8}q^{1/4}\bar N^{-3/8}$, so this penalty vanishes for large $\bar N$, although more slowly than the loss \eqref{eq:loss}. Table~\ref{tab:fit} gives the exact values of $F_{\omega\omega}$ and $F^{\rm (n)}_{\omega\omega}$ for the working points of Fig.~\mfig{fig:spectrum}(b) of the main text. A working point chosen for a fitted line, with a stronger port coupling and hence a larger $\kappa$, reduces the penalty: for $\bar N=10^3$, it gives $0.88$ and $0.86$ of the bound for $q=20$ and $40$, and for $\bar N=10^4$, $0.96$ and $0.95$.

\begin{table}[t]
\caption{Fisher information of the critical protocol, in units of $4\bar N/\gamma_l$, at the working points of Fig.~\mfig{fig:spectrum}(b) of the main text. ``Known'': $F_{\omega\omega}$ of Eq.~\eqref{eq:Fab}, i.e., the Whittle formula \eqref{eq:whittle}, with the heights of the line and of the floor known. ``Fitted'': $F^{\rm (n)}_{\omega\omega}$ of Eq.~\eqref{eq:Fnuis}, with the floor and the scale of the line as nuisance parameters, i.e., estimated from the same record. Both are computed from the exact spectrum \eqref{eq:Sexact}, with the integrals over $|\Omega|\le3\times10^3\gamma$.}
\label{tab:fit}
\begin{ruledtabular}
\begin{tabular}{ccccccc}
 & \multicolumn{2}{c}{$q=1.43$} & \multicolumn{2}{c}{$q=20$} & \multicolumn{2}{c}{$q=40$}\\
\cline{2-3}\cline{4-5}\cline{6-7}
$\bar N$ & known & fitted & known & fitted & known & fitted\\
\hline
$10^2$ & 0.901 & 0.833 & 0.860 & 0.597 & 0.824 & 0.491 \\
$10^3$ & 0.973 & 0.939 & 0.963 & 0.815 & 0.955 & 0.751 \\
$10^4$ & 0.987 & 0.981 & 0.985 & 0.953 & 0.984 & 0.936 \\
\end{tabular}
\end{ruledtabular}
\end{table}

\end{document}